\documentclass[a4paper,11pt]{amsart}
\usepackage{algcompatible}
\usepackage{graphicx}
\usepackage{multirow}
\usepackage{latexsym}
\usepackage{amsmath}
\usepackage{amsthm}
\usepackage{amssymb}
\usepackage{booktabs}
\usepackage{enumitem}
\usepackage{lscape}
\RequirePackage[colorlinks=true,citecolor=blue,urlcolor=blue]{hyperref}
\usepackage{ulem}
\usepackage{xcolor}
\usepackage{caption}
\usepackage{subcaption}
\usepackage{float}
\usepackage{hyperref}
\usepackage{comment}
\usepackage{eurosym}
\usepackage{subcaption}
\newtheorem{proposition}{Proposition}
\newtheorem{remark}{Remark}

\graphicspath{{figures/}}

\title[Temporal disaggregation of climate variables using affine processes]{
Temporal disaggregation of climate variables using affine processes under time-average constraints}
\author[M. Battach]{Marouane Battach} \author[T. Deschatre]{Thomas Deschatre} \author[P. Gruet]{Pierre Gruet} \author[S. Karbach]{Sven Karbach}

\address{Marouane Battach, Laboratoire des Signaux et Systèmes, CentraleSupélec, Université Paris-Saclay, Gif-sur-Yvette, France} 
\email{marouane.battach@l2s.centralesupelec.fr}
\address{Thomas Deschatre, EDF Lab Paris-Saclay, FiME (Laboratoire de Finance des March\'es de l'\'Energie), Palaiseau, France}
\email{thomas-t.deschatre@edf.fr}
\address{Pierre Gruet, EDF Lab Paris-Saclay, FiME (Laboratoire de Finance des March\'es de l'\'Energie), Palaiseau, France} 
\email{pierre.gruet@edf.fr}
\address{Sven Karbach, Korteweg-de Vries Institute for Mathematics, and Informatics Institute, University of Amsterdam}
\email{s.karbach@uva.nl}

\begin{document}

\begin{abstract}
We propose an algorithm to simulate a $d$-dimensional affine process on a discrete time grid of $l$ points, conditionally on the past and on the average of the process over the grid, a setting that arises in the temporal downscaling of climate model output. The dimension of the problem reduces from $d \times l$ to $d$ by simulating the process iteratively from one time step to the next, updating the average constraint at each step. The conditional density of the random variable to be simulated at each time step is proportional to the transition density of the affine process; the Fourier transform of the ratio between these two densities satisfies a simple recursion in the affine case. This yields an exact rejection sampling algorithm (up to the numerical inversion of the Fourier transform) and an importance sampling algorithm. We apply the method to the hourly downscaling of temperature and wind speed in Clermont-Ferrand, France. Compared with a $K$-nearest-neighbours (analogue) algorithm, the affine models improve the hourly distributions of the wind speed and of the resulting wind power production, a non-linear function of both variables. The method mitigates two limitations of the analogue approach: unrealistic transitions between consecutive days, and, under non-stationarity as in climate projections, the repeated use of the same daily cycles.

\end{abstract}

\maketitle

\section{Introduction}
\subsection{Motivation}
Global climate models (GCMs) are physical models that simulate various variables (temperature, wind, etc.) from the present day to the end of the century. They account for different radiative forcing pathways associated with different socioeconomic scenarios. They are essential for climate impact studies, where climate variables serve as inputs, in many domains including insurance~\cite{eltazarov2023}, agriculture~\cite{savalkar2024}, hydrology~\cite{guo2020}, and energy~\cite{filahi2025}. They are a key source of information to account for climate change and the non stationarities it induces in the data. However, due to limited storage capacity and high computational costs, GCMs provide climate data at coarse spatial and temporal resolutions. These resolutions are insufficient for climate impact studies that may require data on a finer spatial grid or at specific locations, and at an hourly or sub-hourly time resolution, while the models often provide daily data. They also exhibit biases due to the approximations made when solving the physical equations.

\medskip
While spatial downscaling and bias correction, considered in ~\cite{michelangeli2009, robin2019}, are of particular importance, we focus on temporal downscaling, also called temporal disaggregation. Given coarse-resolution data of continuous or discrete time averages
\[ X_i^{\Delta} = \Delta^{-1}\int_{(i-1)\Delta}^{i\Delta} X_s\,ds \quad \text{or} \quad X_i^{\Delta} = \frac{1}{l}\sum_{r=1}^{l} X_{(i-1)\Delta + r\Delta/l}, \qquad i=1,2,\ldots, \]
our objective is to simulate fine-resolution data on a discrete grid,
\[X_{k\delta} = X_{(i-1)\Delta + r\Delta/l}, \qquad r=1,\ldots,l,\qquad i=1,2,\ldots, \]
with $l = \Delta / \delta \in \mathbf{N}\setminus \{0\}$ and $k = (i-1)\Delta/\delta + r$. Several statistical methods exist to handle this problem, and the choice may depend on the data under consideration. Some methods have been developed specifically for temperature~\cite{walter1967, johnson1977b, parton1981}: they rely on deterministic sinusoidal models and require the daily minimum and maximum temperatures. For precipitation, numerous methods are based on random cascade models~\cite{molnar2005, muller2018}. \cite{forster2016} propose an open-source tool with specific methods for temperature, humidity, wind speed, short-wave radiation, and precipitation.

\medskip
More generic methods have also been developed, such as the $K$-Nearest Neighbours (KNN) algorithm~\cite{sharif2013, mezghani2009, gorner2021, zabel2023} or generative AI methods for high dimensional settings (large spatial grids) \cite{schmidt2025, schillinger2026}. The KNN method is one of the simplest, and can be applied to different climate variables. 
To construct hourly data from a daily average $X_i^{\Delta}$, one chooses at random a day $i'$, called the analogue, among the $K$ days of a dataset with hourly values whose daily averages are closest to $X_i^{\Delta}$, according to a predefined distance (which may depend on a state vector), in a dataset with hourly values. The cycle $X_{(i'-1)\Delta+r\Delta/l} - X_{i'}^{\Delta}$ is then associated with $X_i^{\Delta}$ to reconstruct the hourly data:
\[X_{(i-1)\Delta + r\Delta/l} = X_i^{\Delta} + X_{(i'-1)\Delta+r\Delta/l} - X_{i'}^{\Delta},\qquad r=1,\ldots,l.\]
If the data are positive (e.g.\ wind speed or precipitation), the cycle can be applied multiplicatively. Two main issues arise with this method: i) the transition between two consecutive days is not taken into account, so that abrupt, unrealistic jumps may occur~\cite{zabel2023}; ii) the KNN selection may retain only a restricted subset of analogues, especially when projecting onto a future climate, thereby underestimating the variability of the data~\cite{benseddik2026}. \cite{benseddik2026} takes into account the last value of the previous day in the KNN algorithm to overcome limitation i).

\medskip
Our work belongs to another family of approaches, based on stochastic weather generators, i.e.\ stochastic models $(X_t)_{t \geq 0}$ for the variables of interest. These allow one to generate sub-daily data from the stochastic model, but without any guarantee that the average of the generated sub-daily values equals the daily one. \cite{koutsoyiannis2001, kossieris2018} apply a multiplicative correction to enforce the daily average constraint, which can affect the transition from one day to the next. A rejection sampling algorithm is used instead in~\cite{aguiar1992, allard2015}. It can be computationally expensive, especially when the number of intraday time steps, which sets the dimension of the problem, is large. Furthermore, they need to introduce a tolerance parameter to relax the constraint in order to build their simulation method, so that the constraint is not satisfied exactly. To address these issues, in this paper we consider a stochastic process $(X_t)_{t  \geq 0}$ with values in $\mathbf{R}^d$, defined on a probability space $(\Omega, \mathcal{F}, \mathbf{P})$, and we seek to simulate, for $i \geq 1$, the law of $Y_{i\Delta} = (X_{(i-1)\Delta + r\delta})_{r=1,\ldots,l} \in \mathbf{R}^{d \times l}$ conditionally on $X_i^{\Delta}$ and on the $\sigma$-algebra $\mathcal{F}_{(i-1)\Delta} = \sigma\big(X_{k\delta}, \; k \leq (i-1)\Delta/\delta\big)$. More generally, we want to simulate $Y_{i\Delta}$ conditionally on $WY_{i\Delta}$ and $\mathcal{F}_{(i-1)\Delta}$, where $W \in \mathcal{M}_{p, d\times l}(\mathbf{R})$ for some $1 \leq p \leq d \times l$. If the process $(X_t)_{t \geq 0}$ is Gaussian, it is well known that this conditional law is Gaussian with explicit mean and covariance matrix; see, e.g.,~\cite{sottinen2014}. Otherwise, one must resort to computational statistics methods, such as those studied in~\cite{hu2025} and references therein. \cite{hu2025} propose a rejection sampling algorithm to simulate random variables under linear or non-linear constraints. However, the dimension of the problem, $d \times l$, increases linearly with the number of time steps $l$, which can lead to a very small acceptance rate in climate applications (for instance when $d=2$ and $l=24$). By contrast, we will provide a simulation method for this conditional law that goes beyond the Gaussian framework and can handle a sufficiently large number of time steps $l$.

\subsection{Main results} First, the paper proposes an algorithm to simulate $Y_{i\Delta}$ conditionally on $WY_{i\Delta}$ and on $\mathcal{F}_{(i-1)\Delta}$ for the class of affine processes, consisting of Markov processes whose Laplace transforms have the form
\[
\mathbf{E}[e^{u^{\top}X_T} | X_t =x] = \exp\big(\phi(t,T,u) + x^{\top}\psi(t,T,u)\big),\;0\leq t \leq T,\;u \in i\mathbf{R}^d,
\]
see~\cite{duffie2003, filipovic2009}. The class of affine processes includes a wide range of models, such as the multivariate Ornstein-Uhlenbeck (OU) process, the Cox-Ingersoll-Ross (CIR) process, stochastic volatility models, L\'evy-driven OU processes, and goes beyond the Gaussian framework. They have been widely used to model climate data. Concerning temperature, \cite{mostafa2025} use a seasonal OU process driven by a Brownian motion, \cite{benth2005} an OU process driven by a L\'evy process, and \cite{benth2011, alfonsi2024} consider stochastic volatility models. \cite{richardson1981} models the minimum and maximum temperature, as well as the solar irradiance, by a three-dimensional AR(1) process, which is a discrete-time analogue (exact discretisation) of the OU process; see also the review of~\cite{wilks1999}. \cite{aguiar1992} also use an AR(1) model to model the hourly clearness index. \cite{bensoussan2016} consider a CIR process to model wind speed data, while \cite{benth2019} rely on a CARMA-CIR process, which is also an affine process, \cite{arenas2020} on an OU process and \cite{chatziandreou2026pricingsemistatichedginggreen} on higher-order CARMA processes.

\medskip
The algorithm relies on Proposition~\ref{prop:markov} and Proposition~\ref{prop:fourier}. Proposition~\ref{prop:markov} yields a general result on the conditional density of $Y_{i\Delta}$ given $WY_{i\Delta}$ and on $X_{(i-1)\Delta}$, which, by the Markov property, is equivalent to conditioning on $\mathcal{F}_{(i-1)\Delta}$. It is possible to simulate iteratively $X^{(i)}_r = X_{(i-1)\Delta+r\delta}$ from $X^{(i)}_{r-1} = X_{(i-1)\Delta+(r-1)\delta}$ and $S^{(i)}_{n} = s - \sum_{r=1}^{n-1}W_r  X_{(i-1)\Delta+r\delta}$, where $W = \begin{pmatrix}
W_1&\ldots&W_l\end{pmatrix}$ and $s$ is the observed value of $WY_{i\Delta}$. In particular, we show that the conditional density $p_{X^{(i)}_{n}\mid S_n^{(i)},\,X^{(i)}_{n-1}}(x\mid s,y)$ is proportional to the transition probability of the Markov chain, and the ratio of the two densities, $q_n^{(i)}$, satisfies a recursion in $n$. The dimension of the problem now reduces from $d \times l$ to $d$ and is independent of $l$. Proposition~\ref{prop:fourier} gives a result to compute the Fourier transform of the density ratio $q_n^{(i)}$ in an efficient way for the class of affine processes. After an inverse Fourier transform, it is then possible to simulate $X^{(i)}_r$, $r=1,\ldots,l$, according to its law given $WY_{i\Delta}$ and $\mathcal{F}_{(i-1)\Delta}$, using a rejection or an importance sampling algorithm, for affine processes, a class that goes beyond the Gaussian framework. In the particular case of the multifactor CIR process, we also provide an exact sampling algorithm in Proposition~\ref{prop:cir_exact_multi}.

\medskip
Second, we provide a new method for the joint temporal downscaling of wind speed and temperature. We consider two different models lying in the class of affine processes for the temperature and wind speed data in Clermont-Ferrand\footnote{Météo France data, available at \url{https://meteo.data.gouv.fr/}: the ID of the station is 63113001.}. The first model consists of a two-factor OU model: each variable is modelled by the sum of two OU processes, to represent the autocorrelation structure of the data. The model also includes intraday seasonality in the mean and the variance. Since the model is Gaussian, there is no guarantee that the wind speed remains positive. We use the results of~\cite{botev2017} to impose this positivity constraint. The second model combines the two-factor OU model for temperature with a two-factor CIR model for wind speed. The positivity of the wind speed is then guaranteed by construction. We also propose an inference method in order to take into account the evolution of the distribution between past and future data, which is essential for climate data, due to climate change. Downscaling with both affine process models improves the distribution of wind production compared to the results obtained with the KNN method developed by~\cite{benseddik2026}. They also produce realistic transitions of the data from one day to the next and provide more variability than the KNN algorithm, which uses only half of the days in the estimation dataset.

\subsection{Organisation of the paper} Section~\ref{sec:simulation} includes the different mathematical results, namely Proposition~\ref{prop:markov} and Proposition~\ref{prop:fourier}. Section~\ref{sec:numerical} provides a numerical illustration based on simulation, for the conditional simulation of different affine processes under an average constraint. The numerical application to temporal downscaling of temperature and wind speed is presented in Sections~\ref{sec:models} and~\ref{sec:application}. Section~\ref{sec:models} describes the affine models used for downscaling, and Section~\ref{sec:application} assesses the performance of the downscaling method. Proofs are deferred to Appendix~\ref{app:proofs}.

\section{Conditional law of the process on a discrete-time grid}
\label{sec:simulation}

\subsection{Conditional simulation for Markovian processes}
\label{sec:markov}
From now on, we assume that the process $(X_t)_{t \geq 0}$ is Markovian. Hence, the law of $Y_{i\Delta}$ conditionally on $\mathcal{F}_{(i-1)\Delta}$ and $WY_{i\Delta}$ is the same as the one conditioning on $X_{(i-1)\Delta}$ instead of $\mathcal{F}_{(i-1)\Delta}$. The discrete time process $(X_{k\delta})_{k \geq 0}$ is then a (inhomogeneous) Markov chain. In the following, we assume that $(X_t)_{t \geq 0}$ admits transition densities with respect to the Lebesgue measure. Set $X^{(i)}_n = X_{(i-1)\Delta + n \delta}$ for $n=0,\ldots,l$ (hence, $X^{(i)}_{0} = X^{(i-1)}_{l}$) and denote by $p^{(i)}_n(\cdot\mid y)$ the density of $X^{(i)}_n$ conditionally on $X^{(i)}_{n-1} =y$. Proposition~\ref{prop:markov} provides a general result to compute the density of the conditional law in a recursive way. The proof is given in Appendix~\ref{app:proof_of_prop_markov}.  

\begin{proposition} \label{prop:markov}
Let $i\ge 1$ and write $W=\begin{pmatrix}W_1 & \cdots & W_{l}\end{pmatrix}$, where $W_k\in\mathcal M_{p,d}(\mathbf R)$
for $k=1,\ldots,l$, and assume that $W_{l}$ has rank $p$ (so that $p\le d$). Define
\[
S^{(i)}_n=\sum_{r=n}^{l}W_r X^{(i)}_r, \qquad n=1,\ldots,l .
\]
For $n=1,\ldots,l$, let $q^{(i)}_n(\cdot\mid y)$ be the density of $S_n^{(i)}$ conditionally on $X^{(i)}_{n-1}=y$.
Then the following hold.
\begin{enumerate}
\item[(i)] $q^{(i)}_{l}(\cdot\mid y)$ is the density of $W_{l}X^{(i)}_{l}$ conditionally on $X^{(i)}_{l-1}=y$, and
for $n=l-1,\ldots,1$,
\begin{equation} \label{eq:q_recursive}
q^{(i)}_{n}(s\mid y)=\int_{\mathbf R^d} q^{(i)}_{n+1}\big(s-W_{n}x\mid x\big)\,p^{(i)}_{n}(x\mid y)\,dx.
\end{equation}

\item[(ii)] For $n=1,\ldots,l-1$, the conditional density of $X^{(i)}_n$ given $(S^{(i)}_n,X^{(i)}_{n-1})$ is
\[
p_{X^{(i)}_{n}\mid S_n^{(i)},\,X^{(i)}_{n-1}}(x\mid s,y)
= p^{(i)}_{n}(x\mid y)\,\frac{q^{(i)}_{n+1}\big(s-W_{n}x\mid x\big)}{q^{(i)}_{n}(s\mid y)}.
\]

\end{enumerate}
\end{proposition}
Proposition~\ref{prop:markov} provides the basis for rejection sampling and
importance sampling algorithms~\cite{robert1999} whenever the transition distribution of the
Markov chain, that is, the conditional distribution of $X_n^{(i)}$ given
$X_{n-1}^{(i)}$, can be simulated and the densities $q_{n+1}^{(i)}$ can be
evaluated. Both algorithms start from $x_0^{(i)}$ and $s_1^{(i)}$, the target
value of the linear constraint, and sequentially simulate $X_n^{(i)}$
conditionally on $X_{n-1}^{(i)}=x_{n-1}^{(i)}$ and $S_n^{(i)}=s_n^{(i)}$.
After simulating $X_n^{(i)}=x_n^{(i)}$, the residual constraint is updated as
\[
  s_{n+1}^{(i)}=s_n^{(i)}-W_n x_n^{(i)}.
\]
At step $n\le l-1$, a candidate $Y$ is first generated from the proposal
density $p_n^{(i)}(\cdot\mid x_{n-1}^{(i)})$, which amounts to simulating one
step of the Markov process between times $(i-1)\Delta+(n-1)\delta$ and
$(i-1)\Delta+n\delta$, starting from $x_{n-1}^{(i)}$.

\smallskip
In the rejection sampling algorithm, we consider the constant $M_{n+1}^{(i)}$ (possibly depending on
$s_n^{(i)}$) such that
\[
  q_{n+1}^{(i)}\bigl(s_n^{(i)}-W_n x\mid x\bigr)\le M_{n+1}^{(i)}
  \quad\text{for every } x\in\mathbf{R}^d .
\]
The candidate $Y$ is accepted with probability
\[
  \frac{q_{n+1}^{(i)}\bigl(s_n^{(i)}-W_n Y\mid Y\bigr)}{M_{n+1}^{(i)}}.
\]
If $Y$ is accepted, we set $x_n^{(i)}=Y$ and update the residual constraint;
otherwise, a new candidate is generated.

\smallskip
In the importance sampling algorithm, the Markov transition density
$p_n^{(i)}(\cdot\mid x_{n-1}^{(i)})$ is used as the proposal density. The
unnormalized importance weight at step $n$ is
$q_{n+1}^{(i)}\bigl(s_n^{(i)}-W_n Y\mid Y\bigr)$.

\smallskip
At the last step $n=l$, $X_l^{(i)}$ is simulated from its conditional
distribution given $W_l X_l^{(i)}=s_l^{(i)}$ and $X_{l-1}^{(i)}=x_{l-1}^{(i)}$.

\medskip
These algorithms only involve densities on $\mathbf{R}^d$ (one step at a
time), instead of $\mathbf{R}^{d\times l}$ as when simulating entire
trajectories and rejecting those that do not satisfy the linear constraint, as
in~\cite{aguiar1992, allard2015}, or as in the rejection sampling algorithm
of~\cite{hu2025}.

\begin{remark}
The Markov property is not that restrictive as we can enlarge the dimension of the process $(X_t)_{t\geq 0}$. For instance, if we model one-dimensional data $X$ by the sum of two Markovian process $X^1$ and $X^2$, the sum of the two processes $X = X^1 + X^2$ is not Markovian but the two dimensional process $(X^1, X^2)$ is Markovian. However, it comes at the cost of a higher dimension in the process. 
\end{remark}

\begin{remark}
Let $Z^{(i)}_n=\big(X^{(i)}_n,\;s-\sum_{r=1}^{n}W_rX^{(i)}_r\big)$, with $Z^{(i)}_0=(X^{(i)}_0,s)$.
Its transition kernel is degenerate,
\[
\mathbf P\big(Z^{(i)}_n\in(dx,d\sigma')\mid Z^{(i)}_{n-1}=(y,\sigma)\big)
=p^{(i)}_n(x\mid y)\,dx\;\delta_{\sigma-W_nx}(d\sigma'),
\]
i.e.\ it has density $p^{(i)}_n(x\mid y)$ with respect to the reference measure
$dx\otimes\delta_{\sigma-W_nx}(d\sigma')$. Since the second component of $Z_n^{(i)}$ is a deterministic function of
$(Z_{n-1},X_n)$, the density of $Z^{(i)}_n$ reduces to that of $X^{(i)}_n$,  which is $p^{(i)}_n(x\mid y)$. By the Markov property, conditioning on $\{S^{(i)}_1=s\}$ and $Z^{(i)}_{n-1}=(y,\sigma)$ is the same as
conditioning on $(X^{(i)}_{n-1}=y,\;S^{(i)}_n=\sigma)$, so that (ii) reads
\[
\mathbf P\big(Z^{(i)}_n\in(dx,d\sigma')\mid Z^{(i)}_{n-1}=(y,\sigma),\,S^{(i)}_1=s\big)
=p^{(i)}_n(x\mid y)\,\frac{h_n(x,\sigma')}{h_{n-1}(y,\sigma)}\,dx\;\delta_{\sigma-W_nx}(d\sigma'),
\]
with $h_n(x,\sigma)=q^{(i)}_{n+1}(\sigma\mid x)$. This is the Doob's $h$-transform of the kernel of $Z^{(i)}$, see~\cite{doob1957}. Doob's $h$-transform is a classical tool to simulate a Markov process conditioned on its terminal value
\cite{doob1957}. This is precisely the situation here: the constraint $S^{(i)}_1=s$ is
equivalent to the terminal condition $\sigma_l=0$ on the second component of the augmented chain $Z^{(i)}_n$.
\end{remark}

\begin{remark}
    The results of Proposition~\ref{prop:markov} cannot be applied for variables such as rainfall, which has positive probability mass at 0: we cannot use a model having a transition density with respect to the Lebesgue measure. 
\end{remark}

\subsection{Conditional simulation for affine processes}

The sampling algorithms require the knowledge of $q_{n}^{(i)}$, that can be computed recursively from Proposition~\ref{prop:markov}. However, the different integrals involved in Proposition~\ref{prop:markov} are not tractable in practice, except in the Gaussian case. To handle this issue, we introduce in this section the class of affine processes~\cite{duffie2003, filipovic2009}. 
The Markovian process $(X_t)_{t \geq 0}$ with state space $\mathbf{D} = \mathbf{R}_+^{d'} \times \mathbf{R}^{d-d'}$ is said to be affine if for every $u \in i\mathbf{R}^d$, with $i^2 = -1$, and $T \geq t \geq 0$, there exists $\phi(t,T,u) \in \mathbf{C}$ and $\psi(t,T,u) \in \mathbf{C}^d$ such that
\begin{equation} \label{eq:affine}
\mathbf{E}[e^{u^{\top}X_T} | X_t =x] = \exp\big(\phi(t,T,u) + x^{\top}\psi(t,T,u)\big).
\end{equation}
We furthermore assume that \eqref{eq:affine} is valid for all $\mathcal{U} = \mathbf{C}_{-}^{d'} \times i\mathbf{R}^{d-d'}$ with $\mathbf{C}_-^{d'} = \{z \in \mathbf{C}^{d'} \mid \mathrm{Re}(z) \leq 0\}$, requiring for the process $(X_t)_{t \geq 0}$ to be strongly regular affine, which consists in technical conditions that are not restrictive in the different models generally used in the literature, see~\cite[Definition 2.9 and Lemma 3.1]{filipovic2009}, and also Remark~\ref{rem:strongly}. In that case, an affine process has a semi-martingale representation with triplet $(B, C, \nu)$ where $B$, $C$ and $\nu$ are linear in the components of $X$, with time dependent coefficients, see \cite[Theorem 2.14]{filipovic2009}. For instance, if the process $(X_t)_{t \geq 0}$ is continuous and homogeneous, it must admit the representation
\[
X_t = x + \int_0^t (\beta_0(s) + \sum_{i=1}^d \beta_i(s) X^i_s)ds + \int_0^t \sigma(s,X_s)dW_s, \quad t \geq 0,
\]
where $W$ is a $d$-dimensional Brownian motion, $\beta_i(t) \in \mathbf{R}^d$, $\sigma(x,t)\sigma(x,t)^{\top} = \alpha_0(t) + \sum_{i=1}^{d'} \alpha_i(t) x^i$, and $\alpha_i(t)$ are $d$-dimensional symmetric matrices. Furthermore, the functions $\phi$ and $\psi$ verify some generalized Riccati differential equations, see Section 4 of \cite{filipovic2009}.

\begin{remark} \label{rem:strongly} If the process is homogeneous, we only need for the process to be stochastically continuous in order to be strongly regular~\cite{keller2011}, that is for all $t \geq 0$ and $\epsilon > 0$, 
\[
\lim_{s\to t} \mathbf{P}(|X_s-X_t| > \epsilon) = 0.
\]
This condition is not restrictive at all for our purpose, as it only precludes models with jumps at deterministic times. 
\end{remark}

\begin{remark}
    We can consider affine processes on other spaces than $\mathbf{R}_+^{d'} \times \mathbf{R}^{d-d'}$, see for instance~\cite{cuchiero2016}.
\end{remark}

\medskip
Proposition~\ref{prop:fourier} gives a tractable method to compute the Fourier transform of the density ratio $q_n^{(i)}$. The proof is given in Appendix~\ref{app:proof_of_prop_fourier}. It translates the recursion equations~\eqref{eq:q_recursive} into the Fourier domain when the process is affine. The quantity $q_n^{(i)}$ can then be computed by Fourier inverse transform, and we can then simulate the constrained average process using the sampling algorithms of Section~\ref{sec:markov}. Conditional simulation of affine processes using Fourier transform has been considered for the exact simulation of the Heston model in~\cite{broadie2006}.

\begin{proposition}
\label{prop:fourier}
For $u \in i \mathbf{R}^p$, let
\[
    \widehat q^{(i)}_{n}(u\mid y)
    =
    \int_{\mathbf{R}^p}
        e^{ u^{\top} s}
        q^{(i)}_{n}(s\mid y)\,ds.
\]
Let $t_n^{(i)} = (i-1)\Delta + n\delta$ for $i \geq 1$ and $n = 0,\ldots,l$. If $(X_t)_{t \geq 0}$ verifies~\eqref{eq:affine}, we have
\[
    \widehat q^{(i)}_{n}(u\mid y)
    =
    \exp\left(
        A^{(i)}_n(u)+ B^{(i)}_n(u)^{\top} y
    \right),
    \qquad n=1,\ldots,l,
\]
where
\[
    A^{(i)}_{l+1}(u)=0,
    \qquad
    B^{(i)}_{l+1}(u)=0,
\]
and the functions $A_n$ and $B_n$ satisfy the backward recursion
\[
    \left\{
    \begin{aligned}
        A^{(i)}_n(u)
        &=
        A^{(i)}_{n+1}(u)
        +
        \phi\left(t^{(i)}_{n-1}, t^{(i)}_{n},
            W_n^\top u + B^{(i)}_{n+1}(u)
        \right),
        \\
        B^{(i)}_n(u)
        &=
        \psi\left(t^{(i)}_{n-1}, t^{(i)}_{n},
            W_n^\top u + B^{(i)}_{n+1}(u)
        \right).
    \end{aligned}
    \right.
    \qquad n=l,\ldots,1
\]

\end{proposition}

\section{Numerical experiments with the importance sampling algorithm}
\label{sec:numerical}

In this section, we consider the results of Section~\ref{sec:simulation} and in particular of Proposition~\ref{prop:fourier} in order to simulate affine processes under an average constraint, using the corresponding importance sampling algorithm. 

\subsection{Multivariate Ornstein-\"Uhlenbeck process} We consider a multivariate OU process satisfying 
\begin{equation} \label{eq:ou_multi}
dX_t = -AX_t dt + \sigma dW_t, \; X_0=x_0 \in \mathbf{R}^d,
\end{equation}
where $W$ is a $d$-dimensional Brownian motion, while $A$ is a nonsingular $d\times d$ real matrix and $\sigma$ is a $d \times d$ real matrix. 
$X$ then admits the explicit representation
\[
X_t = e^{-At}X_0 + \int_0^t e^{-A(t-s)}\sigma\, dW_s.
\]
It follows that $X$ is a Gaussian process with mean function
\[
\mathbf{E}[X_t] = e^{-At} x_0,\;t\geq 0,
\]
and covariance function
\[
\mathrm{Cov}(X_s,X_t)
=
e^{-A(s-t\wedge s)}\Gamma(t\wedge s)e^{-A^{\top}(t-t\wedge s)},\;t,s\geq 0,
\]
where $t\wedge s$ is the minimum between $t$ and $s$ and
\begin{equation} \label{eq:gammat}
    \Gamma(t)
=
\int_0^t
e^{-Au}\sigma \sigma^{\top} e^{-A^{\top}u}\,du.
\end{equation}
The transition distribution over a time interval of length
$\Delta>0$ is therefore
\[
    X_{t+\Delta}\mid X_t=x
    \sim
    \mathcal{N}\bigl(e^{-A\Delta}x,\Gamma(\Delta)\bigr).
\]
In particular, its affine transform is
\[
    \mathbf{E}\!\left[
        e^{u^\top X_{t+\Delta}}\mid X_t=x
    \right]
    =
    \exp\!\left(
        \phi_\Delta(u)+\psi_\Delta(u)^\top x
    \right),
\]
with
\[
    \phi_\Delta(u)=\frac12 u^\top\Gamma(\Delta)u,
    \qquad
    \psi_\Delta(u)=e^{-A^\top\Delta}u,
    \qquad u\in\mathbf{C}^d.
\]
These expressions supply the affine coefficients required
by the Fourier-Laplace method. They also allow exact
simulation of the transition proposals, so that no time
discretisation of the stochastic differential equation is needed. The conditional law of $X$ given a weighted average is given explicitly in Proposition~\ref{prop:bridge_multi}, which follows directly from the Theorem 3.1 in~\cite{sottinen2014}.

\begin{proposition}\label{prop:bridge_multi}
Let $X$ be the process defined by \eqref{eq:ou_multi}, $\Gamma$ defined in~\eqref{eq:gammat}, and assume that $\sigma $ has full rank. Let $t_l > \cdots > t_1 > t_0 = 0$, and let $W_k \in \mathcal{M}_{p,d}(\mathbf{R})$ for $k=1,\ldots,l$ and assume that $W_l$ has rank $p \leq d$. Then the conditional law of $(X_t)_{t_0 \leq t \leq t_l}$ given $
\sum_{k=1}^l W_kX_{t_k}=y$ is the law of the process $(Z_t)_{t_0 \leq t \leq t_l}$ defined by
\[
Z_t
=
X_t
-\sum_{k=1}^l
e^{-A(t-t\wedge t_k)}
\Gamma(t\wedge t_k)
e^{-A^{\top}(t_k-t\wedge t_k)}
W_k^{\top}
C^{-1}
\left(
\sum_{k=1}^l W_k X_{t_k}-y
\right)
\]
with
\[
C
=
\sum_{i,j=1}^l
W_i
e^{-A(t_i-t_i\wedge t_j)}
\Gamma(t_i\wedge t_j)
e^{-A^{\top}(t_j-t_i\wedge t_j)}
W_j^{\top}. 
\]
\end{proposition}

For the numerical comparison, we take $d=p=3$ and
\[
    A=
    \begin{pmatrix}
        1.20 & -0.40 & 0\\
        0.30 & 1.05 & -0.40\\
        0 & 0.30 & 0.90
    \end{pmatrix},
    \qquad
    \sigma\sigma^\top=
    \begin{pmatrix}
        0.81 & -0.36 & 0.1575\\
        -0.36 & 0.64 & -0.28\\
        0.1575 & -0.28 & 0.49
    \end{pmatrix}, \qquad     x_0=
    \begin{pmatrix}
        0.30\\0.20\\0.10
    \end{pmatrix},
\]
where $\sigma$ is the lower triangular Cholesky factor
of the displayed covariance matrix. We consider $l=24$ equally spaced observation times
$t_k=k$, and impose the componentwise average constraint
\begin{equation}
    \label{eq:ou_average_constraint}
    \frac{1}{24}\sum_{k=1}^{24}X_{t_k}
    =
    s,
    \qquad
    s=
    \begin{pmatrix}
        0.040\\0.045\\0.050
    \end{pmatrix}.
\end{equation}
We generate $100$ trajectories using the Fourier-Laplace importance sampling method, or directly from Proposition~\ref{prop:bridge_multi}. For the Fourier-Laplace sampler, each of the first $23$ steps uses $600$ candidate states drawn from the exact Gaussian transition distribution. 
The final state is determined by
\[
    X_{24}=24s-\sum_{k=1}^{23}X_k.
\]

\medskip
Since $\psi_\Delta$ is linear, the conditional density
of each remaining weighted sum depends on the current
state through a translation. The implementation exploits
this property by precomputing a three-dimensional density
table for each step. Fourier inversion uses a uniform tensor grid on
$[-1.5,1.5)^3$, with spacing $1/32$ in each coordinate,
giving $96^3$ grid points.
The density is computed by Fourier inversion and evaluated between grid points using trilinear interpolation.

\begin{figure}[H]
    \centering
    \includegraphics[width=0.8\linewidth]{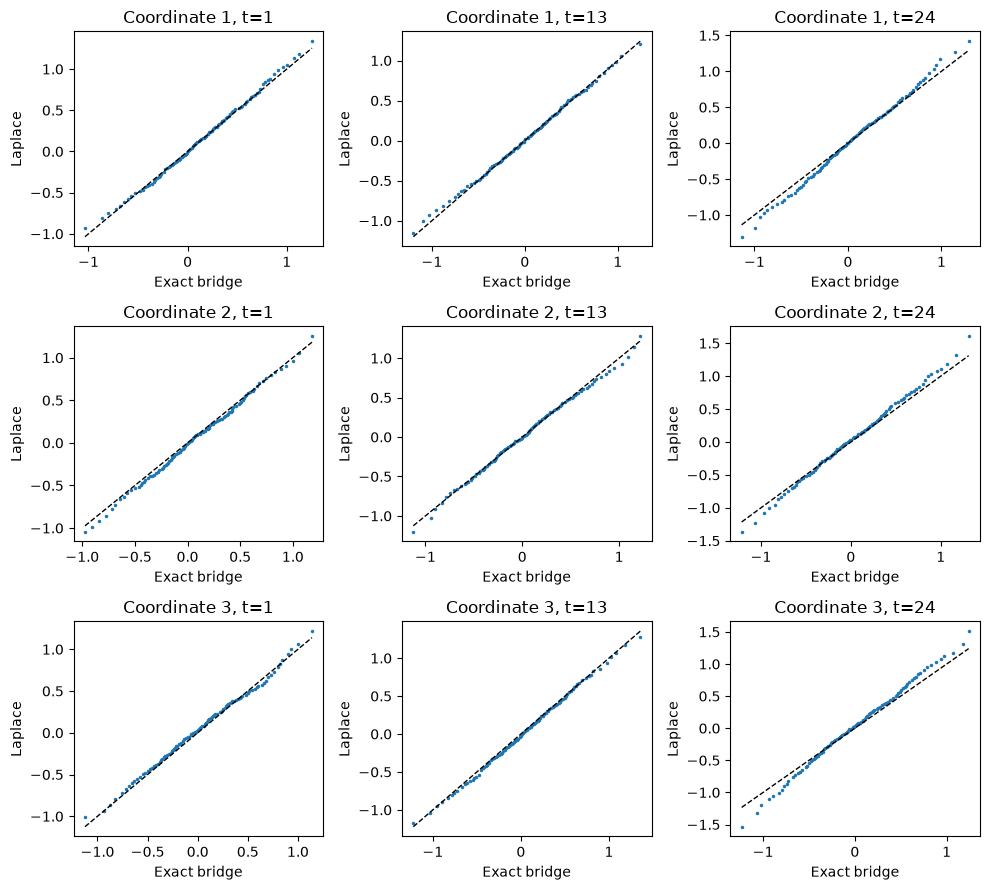}
    \caption{
    Quantile-quantile plots between the three-dimensional OU process
    conditioned on the average~\eqref{eq:ou_average_constraint} generated with the Fourier-Laplace importance sampling method and the one generated using Proposition~\ref{prop:bridge_multi}, using $100$ trajectories per method. Rows correspond to the three coordinates, and columns to observation times $t=1$, $t=13$, and $t=24$.}
    \label{fig:ou_qq}
\end{figure}

Figure~\ref{fig:ou_qq} compares the empirical marginal
quantiles at times $t=1$, $t=13$, and $t=24$ obtained with the two methods.  The central quantiles generally follow the diagonal,
indicating broadly similar conditional marginal
distributions.
Visible departures occur in the tails, particularly
for the first coordinate at $t=24$. With $100$ trajectories per method, the extreme empirical
quantiles remain sensitive to sampling variability. Differences may also arise from Fourier inversion,
interpolation, and the finite number of importance
sampling candidates.

\subsection{The multifactor Cox--Ingersoll--Ross process} 

We consider a $d$-factor Cox--Ingersoll--Ross (CIR)
process $X=(X_1,\ldots,X_d)$ satisfying
\begin{equation}
    \label{eq:cir_multi}
    dX_{j,t}
    =
    \kappa_j\bigl(\theta_j-X_{j,t}\bigr)\,dt
    +
    \sigma_j\sqrt{X_{j,t}}\,dW_{j,t},
    \qquad j=1,\ldots,d,
\end{equation}
where the $d$ Brownian motions $W_1, ..., W_d$ are independent,
$\kappa_j,\theta_j,\sigma_j>0$, and
$X_0=x_0\in (0,\infty)^d$ is deterministic.

For a time increment $\Delta>0$, define
\[
    \rho_j=e^{-\kappa_j\Delta},
    \qquad
    c_j=\frac{2\kappa_j}
    {\sigma_j^2(1-\rho_j)},
    \qquad
    \alpha_j=\frac{2\kappa_j\theta_j}{\sigma_j^2}.
\]
The transition distribution is
\[
    X_{j,t+\Delta}
    \mid X_{j,t}=x_j
    \ \sim 
    \frac{1}{2c_j}
    \chi'^2_{2\alpha_j}
    \left(2c_j\rho_jx_j\right),
\]
where $\chi'^2_\nu(\lambda)$ denotes a noncentral
chi-square random variable with $\nu$ degrees of
freedom and noncentrality parameter $\lambda$;
see~\cite[Section 3]{alfonsi2015}. In particular, the CIR process is affine, with
\[
    \mathbf{E}\!\left[
        e^{u^\top X_{t+\Delta}}\mid X_t=x
    \right]
    =
    \exp\!\left(
        \phi_\Delta(u)+\psi_\Delta(u)^\top x
    \right),
\]
where
\[
    \phi_{\Delta}(u)
    =
    -\sum_{j=1}^d
    \alpha_j
    \log\left(1-\frac{u_j}{c_j}\right),
    \qquad
    \psi_{\Delta,j}(u)
    =
    \frac{\rho_ju_j}{1-u_j/c_j},
\]
for $\mathrm{Re}(u_j)<c_j$.
These expressions provide the affine coefficients
required by the Fourier-Laplace method. Moreover, the noncentral chi-square transition law
allows exact simulation of the transition proposals.

We simulate the process conditional on
\begin{equation}
    \label{eq:cir_constraint}
    S=\sum_{n=1}^{l}w_n
    \sum_{j=1}^d X_{j,t_n}=s,
\end{equation}
where $w_n>0$ and $s>0$. Unlike the Gaussian OU process, the conditional
law of the CIR observations is not obtained directly
by Gaussian regression. Nevertheless, the
Poisson-Gamma representation of the CIR transition
law~\cite[Proposition 3.1]{alfonsi2015}
\[
    N\mid X_{j,t}=x
    \sim
    \mathrm{Poisson}(c_j\rho_jx)\text{ and }
    X_{j,t+\Delta}
    \mid X_{j,t}=x,N=k
    \sim
    \mathrm{Gamma}(\alpha_j+k,c_j)
\]
yields an exact conditional sampler, which we use as a reference for the Fourier-Laplace method. 
The following proposition, of which proof is deferred to Appendix~\ref{app:proof_cir_exact_multi}, gives an exact sampling
construction for the conditional distribution
of the observations.

\begin{proposition}
\label{prop:cir_exact_multi}
For $s > 0$, let us define
\[
    R=
    \max_{\substack{1\leq n\leq l\\1\leq j\leq d}}
    \frac{c_j(1+\rho_j)}{w_n},
    \qquad
    A_0=l\sum_{j=1}^d\alpha_j,
    \qquad
    k_\star=
    \max\{0,\lceil Rs-A_0\rceil\},
\]
where $\lceil x\rceil$ denotes the smallest integer greater than or equal to $x$. Let us also consider the following random variables, independent across $j=1,\ldots,d$ and defined recursively for $n=1,\ldots,l$:
\[
    N_{0,j}\sim
    \mathrm{Poisson}(c_j\rho_jx_{0,j}),\qquad
    N_{n,j}\mid N_{n-1,j}
    \sim
    \mathrm{NB}\!\left(\alpha_j+N_{n-1,j},\frac{1}{1+\rho_j}\right),
\]
\[
    a_{n,j}
    =
    \alpha_j+N_{n-1,j}+N_{n,j},\qquad
    M_{n,j}\mid (N_{k,j})_{k=0,\ldots,l}\sim
    \mathrm{NB}\!\left(a_{n,j},\frac{c_j(1+\rho_j)}{Rw_n}\right),
\]
where $\mathrm{NB}(a,p)$ denotes the negative-binomial distribution with probability mass function
\[
    \mathbf{P}(\mathrm{NB}(a,p)=k)
    =
    \frac{\Gamma(a+k)}{\Gamma(a)\,k!}\,
    p^a(1-p)^k,\qquad k\in\mathbb{N}.
\]
Conditionally on $(N_{n,j},M_{n,j})_{n,j}$, let the variables
\[
    G_{n,j}\sim
    \mathrm{Gamma}(a_{n,j}+M_{n,j},1)
\]
be independent, and let $U\sim\mathcal{U}(0,1)$ be independent of all the other variables. Finally, let
\begin{equation}
    \label{eq:cir_acceptance}
    K=
    \sum_{n=1}^{l}\sum_{j=1}^d
    (N_{n-1,j}+N_{n,j}+M_{n,j}),
    \qquad
    a(K)
    =
    (Rs)^{K-k_\star}
    \frac{\Gamma(A_0+k_\star)}
         {\Gamma(A_0+K)}.
\end{equation}

Then, conditionally on $\{U < a(K)\}$, the law of
\begin{equation}
    \label{eq:cir_exact_output}
    Z_{j,t_n}
    =
    \frac{s}{w_n}\,
    \frac{G_{n,j}}
    {\displaystyle
    \sum_{k=1}^{l}\sum_{i=1}^dG_{k,i}},
    \qquad j=1,\ldots,d,\quad n=1,\ldots,l,
\end{equation}
is the same as the law of $(X_{j,t_n})_{j=1,\ldots,d,\;n=1,\ldots,l}$ conditionally on $S=s$, where $X$ is defined in~\eqref{eq:cir_multi} and $S$ in~\eqref{eq:cir_constraint}.
\end{proposition}

\begin{figure}[H]
    \centering
    \includegraphics[width=0.75\linewidth]
        {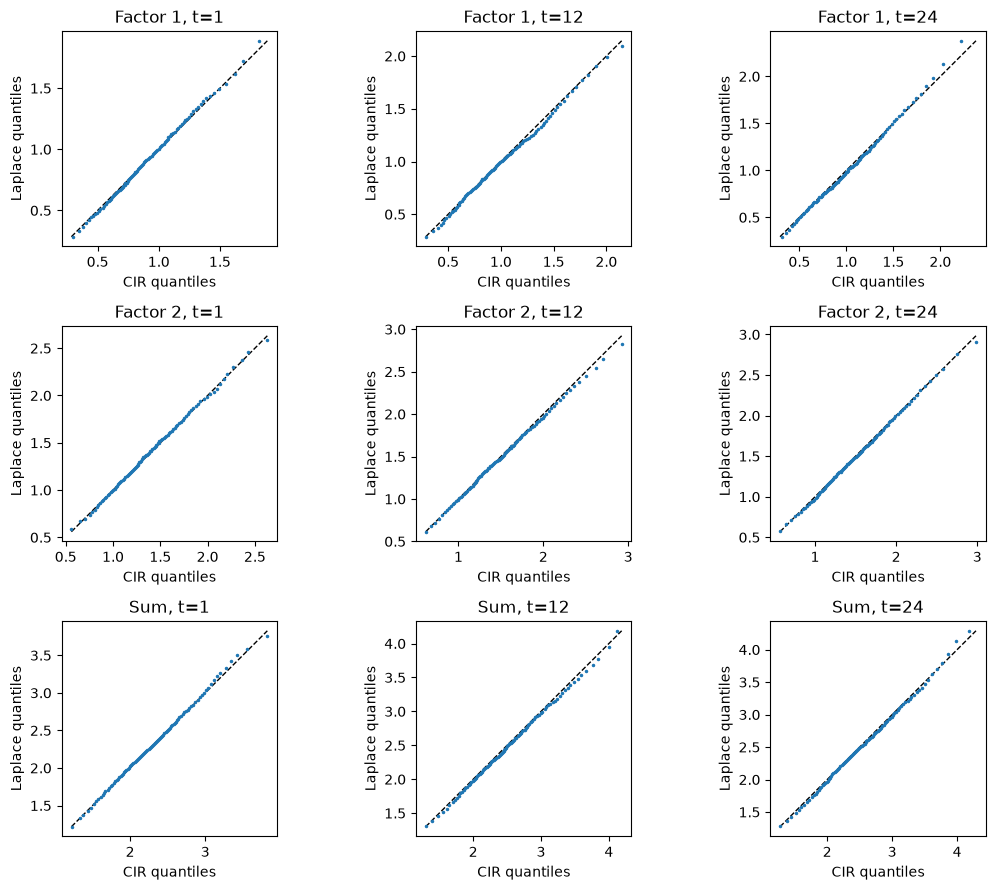}
    \caption{
 Quantile-quantile plots between the two-factor CIR process
    conditioned on the average~\eqref{eq:cir_two_factor_average} generated with the Fourier-Laplace importance sampling method and the one generated using Proposition~\ref{prop:cir_exact_multi}, using $3000$ trajectories per method. Rows correspond to the first factor,
    the second factor, and their sum; columns
    correspond to $t=1,12,$ and $24$.}
    \label{fig:cir_two_factor}
\end{figure}

We compare the exact conditional CIR sampler of
Proposition~\ref{prop:cir_exact_multi} with the
Fourier-Laplace importance sampling method in the two-factor settings, that is when $d=2$. 
We consider $\Delta=1$, $l=24$, and

\[
    \kappa_1 = 0.7,\; \kappa_2=1.1,
    \;
    \theta_1=1.0,\;\theta_2=1.5,\; \sigma_1 = 0.5,\; \sigma_2 = 0.6,\; x_{1,0} = 0.8,\; x_{2,0} = 1.2
\]
The average constraint is
\begin{equation}\label{eq:cir_two_factor_average}
    \frac{1}{l}\sum_{n=1}^{l}
    \left(X_{1,t_n}+X_{2,t_n}\right)=2.5.
\end{equation}
The Fourier--Laplace sampler uses $P=2000$
candidates for each timestep. For each $t_n$, we precompute the conditional density of the remaining
contribution to the average,
\[
    R_n=\frac1l\sum_{k=n+1}^{l}
    \left(X_{1,t_k}+X_{2,t_k}\right),
\]
given the current state $X_{t_n}=x$. This density is tabulated on a three-dimensional grid: the values of $R_n$ range over $[0,6)$ with
spacing $1/64$, while each coordinate of $x$ ranges over $[0,5)$ with spacing $0.25$. 
Density values between grid points are obtained by trilinear interpolation. At the terminal step, the constraint determines the sum of the two factors. 
The conditional density of the first terminal
factor is
\[
    f_T(x\mid z)
    =
    \frac{
        p_\Delta^{(1)}(x\mid z_1)
        p_\Delta^{(2)}(T-x\mid z_2)
    }{
        \displaystyle\int_0^T
        p_\Delta^{(1)}(v\mid z_1)
        p_\Delta^{(2)}(T-v\mid z_2)\,dv
    },
    \qquad 0<x<T,
\]
where $p_\Delta^{(j)}$ denotes the transition
density of factor $j$.
We approximate this density using $4096$ midpoint
bins and sample uniformly within the selected bin.
After drawing $X_{1,t_l}$, we set
$X_{t_l}^{(2)}=T-X_{1,t_l}$. For each method, we generate $3000$ trajectories. Figure~\ref{fig:cir_two_factor} compares marginal
quantiles of the two factors and their sum at
$t=1,\,12,$ and $24$.
The points lie close to the diagonal across the
displayed panels, indicating good agreement
between the sampled marginal distributions.

\section{Two-factor affine models for temperature and wind speed}
\label{sec:models}
In this section, we consider two different affine models in order to perform temporal downscaling of wind speed and temperature at Clermont-Ferrand, France. To assess the ability of the proposed method to perform temporal downscaling in future periods, we consider a first historical period, between 1950 and 1969, for which we use three-hourly data to estimate the models, and a future period, between 2006 and 2025, for which we use daily data that we need to disaggregate. The daily data are the daily averages of the three-hourly data. We have $\delta = 3$ hours, $\Delta = 24$ hours, and $l = 8$. We focus on the month of January.

\subsection{The models}
We consider two models, each consisting of the sum of two independent affine factors, in order to represent the autocorrelation of the data.
\subsubsection*{The OU model}
Let $Y_1$ denote the temperature and $Y_2$ the wind speed. The model is written as
\[
\begin{cases}
Y_{1,t} = m_1(t) + s_1(t) \left(X_{1,t} + X_{2,t}\right),\\[4pt]
Y_{2,t} = m_2(t) + s_2(t) \left(X_{3,t} + X_{4,t}\right),
\end{cases}
\]
for $t \geq 0$, where $m_1$ and $m_2$ (resp.\ $s_1$ and $s_2$) are deterministic functions, periodic with a period of one day, that encode the seasonality in the mean (resp.\ the standard deviation), and $X = (X_1, X_2, X_3, X_4)^{\top}$ represents the noise around these seasonalities, with the OU dynamics
\[
dX_t = -A X_t \, dt + \sigma \, dW_t,
\]
where $W$ is a $4$-dimensional Brownian motion. The matrix $A$ is a $4 \times 4$ diagonal matrix with diagonal entries $\alpha_i$, where $\alpha_i > 0$, and $\sigma$ is a $4 \times 4$ matrix satisfying
\[
\sigma \sigma^{\top} = \begin{pmatrix}
    \sigma_1^2 & 0 & \rho \sigma_1\sigma_3 & 0 \\
    0 & \sigma_2^2 & 0 & \rho \sigma_2 \sigma_4 \\
    \rho \sigma_1\sigma_3 & 0 & \sigma_3^2 & 0\\
    0 & \rho \sigma_2 \sigma_4 & 0 & \sigma_4^2
\end{pmatrix},
\]
where $\sigma_i > 0$ for $i=1,\ldots,4$ and $\rho \in (-1,1)$.
\medskip
The autocorrelation function of each factor $X_i$ (in its stationary regime) is given by $h \mapsto e^{-\alpha_i h}$ for $h \geq 0$. Hence, the autocorrelation of $X_{1,t}+X_{2,t}$ can be written as
\begin{equation}
\label{eq:acf1}
h \mapsto w_1 e^{-\alpha_1 h} + (1-w_1)\, e^{-\alpha_2 h},
\end{equation}
where $w_1 \in [0,1]$, and that of $X_{3,t}+X_{4,t}$ can be written as
\begin{equation}
\label{eq:acf2}
h \mapsto w_2 e^{-\alpha_3 h} + (1-w_2)\, e^{-\alpha_4 h},
\end{equation}
where $w_2 \in [0,1]$. Assuming $\alpha_1 < \alpha_2$ and $\alpha_3 < \alpha_4$, the factors $X_2$ and $X_4$ represent short-term components, in the sense that they capture the behaviour of the autocorrelation at short time scales, while $X_1$ and $X_3$ are long-term components. The correlation between the driving Brownian motions of the long-term components $X_1$ and $X_3$ is the same as that between the short-term components $X_2$ and $X_4$, namely $\rho$. In this Gaussian model, there is no guarantee that the wind speed is positive.
\subsubsection*{The OU-CIR model}
In the second model, we replace the model for the wind speed by a two-factor CIR process. We then have
\[
\begin{cases}
Y_{1,t} = m_1(t) + s_1(t) \left(X_{1,t} + X_{2,t}\right),\\[4pt]
Y_{2,t} = m_2(t) \left(X_{3,t} + X_{4,t}\right),
\end{cases}
\]
where
\[
dX_{i,t} = -\alpha_i X_{i,t}\, dt + \sigma_i \, dW_{i,t}, \quad i=1,2,
\]
and
\begin{equation} \label{eq:cir}
    dX_{i,t} = \alpha_i (\theta_i-X_{i,t})\, dt + \sigma_i \sqrt{X_{i,t}}\, dW_{i,t}, \quad i=3,4.
\end{equation}
The CIR dynamics~\eqref{eq:cir} ensures the non-negativity of the processes $X_{i,t}$, $i=3,4$, for every $t \geq 0$, and hence that of $Y_{2,t}$, provided that $m_2$ is positive. The autocorrelation functions remain of the same form as in the OU model, and there is no longer any correlation between $Y_1$ and $Y_2$.
\subsection{Estimation on the historical period}

To estimate the parameters, we start by considering the data on the historical period, for which the three-hourly data are available. We denote them by $(Y_{1,t_k}, Y_{2,t_k})_{k}$, where $(t_k)_k$ are the observation times, with $t_k = k\delta$.
\subsubsection*{Seasonalities}
\begin{figure}[H]
\begin{tabular}{cc}
      \includegraphics[width=0.45\linewidth]{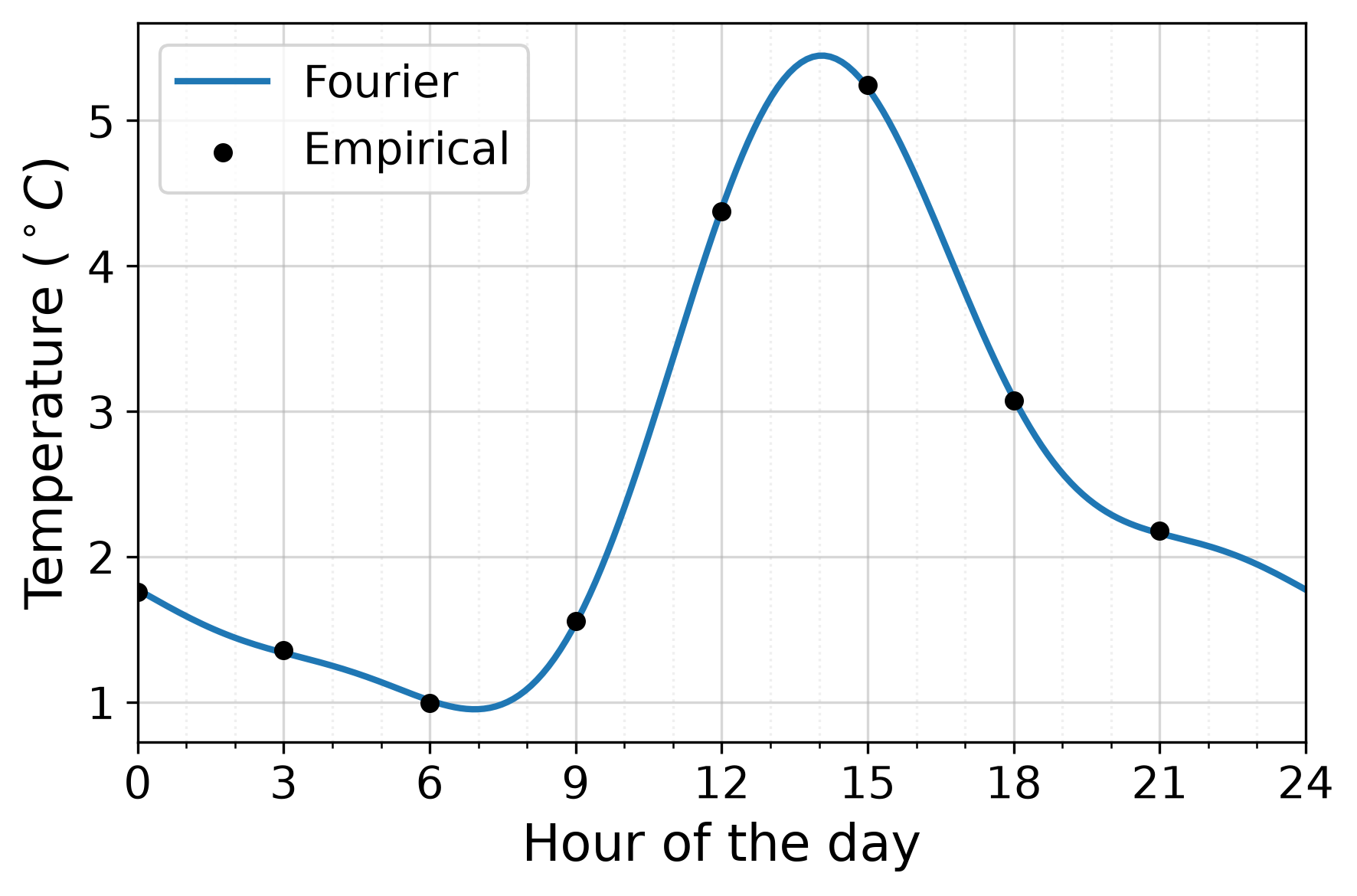}
   &            \includegraphics[width=0.45\linewidth]{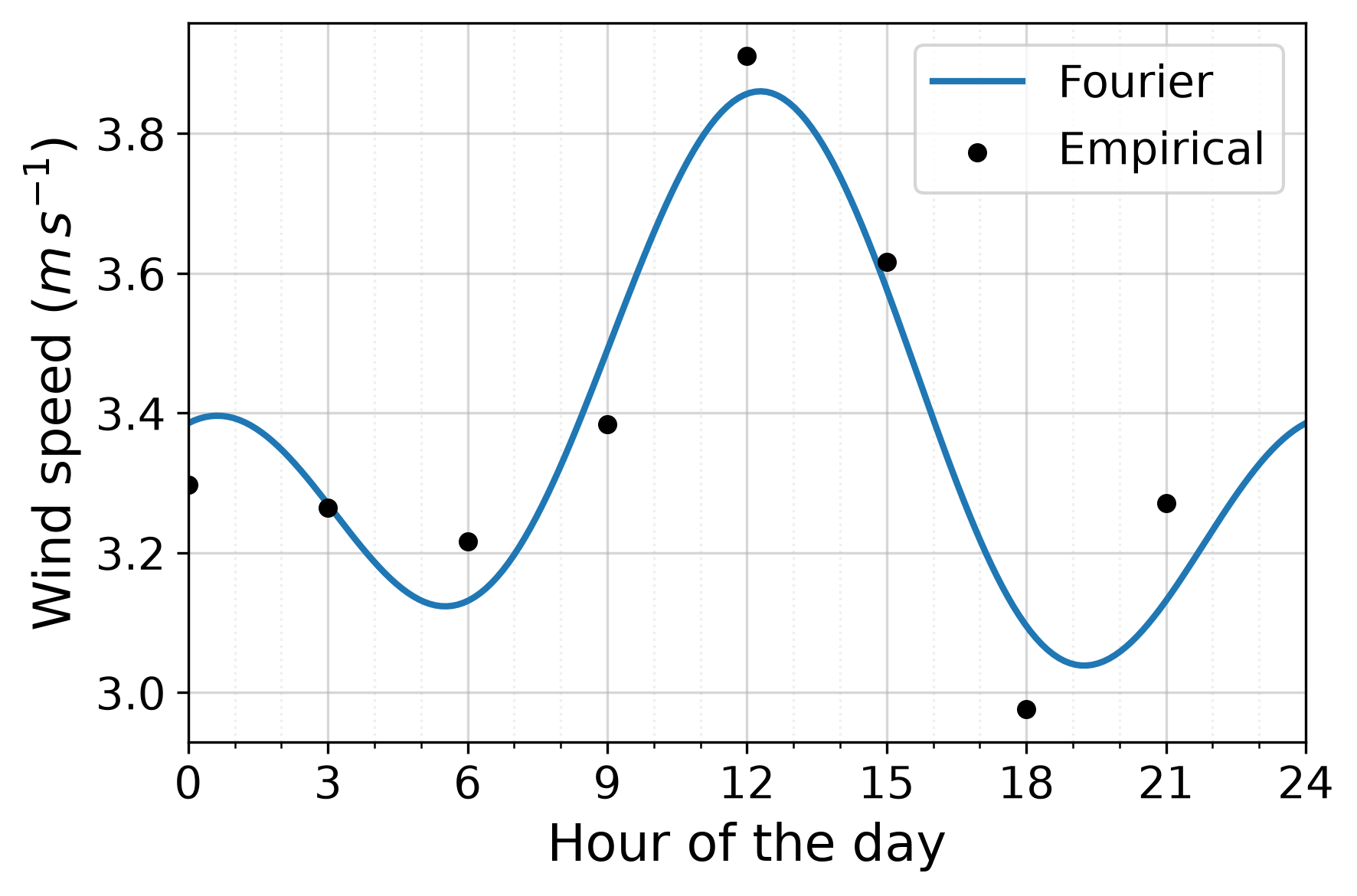}
\\
\end{tabular}
    \centering
    \caption{Estimated seasonal means for the temperature (left) and the wind speed (right). The blue curve corresponds to the Fourier estimation and the black dots to the empirical three-hourly average.}
    \label{fig:m}
\end{figure}

\begin{figure}[H]
\begin{tabular}{cc}
      \includegraphics[width=0.45\linewidth]{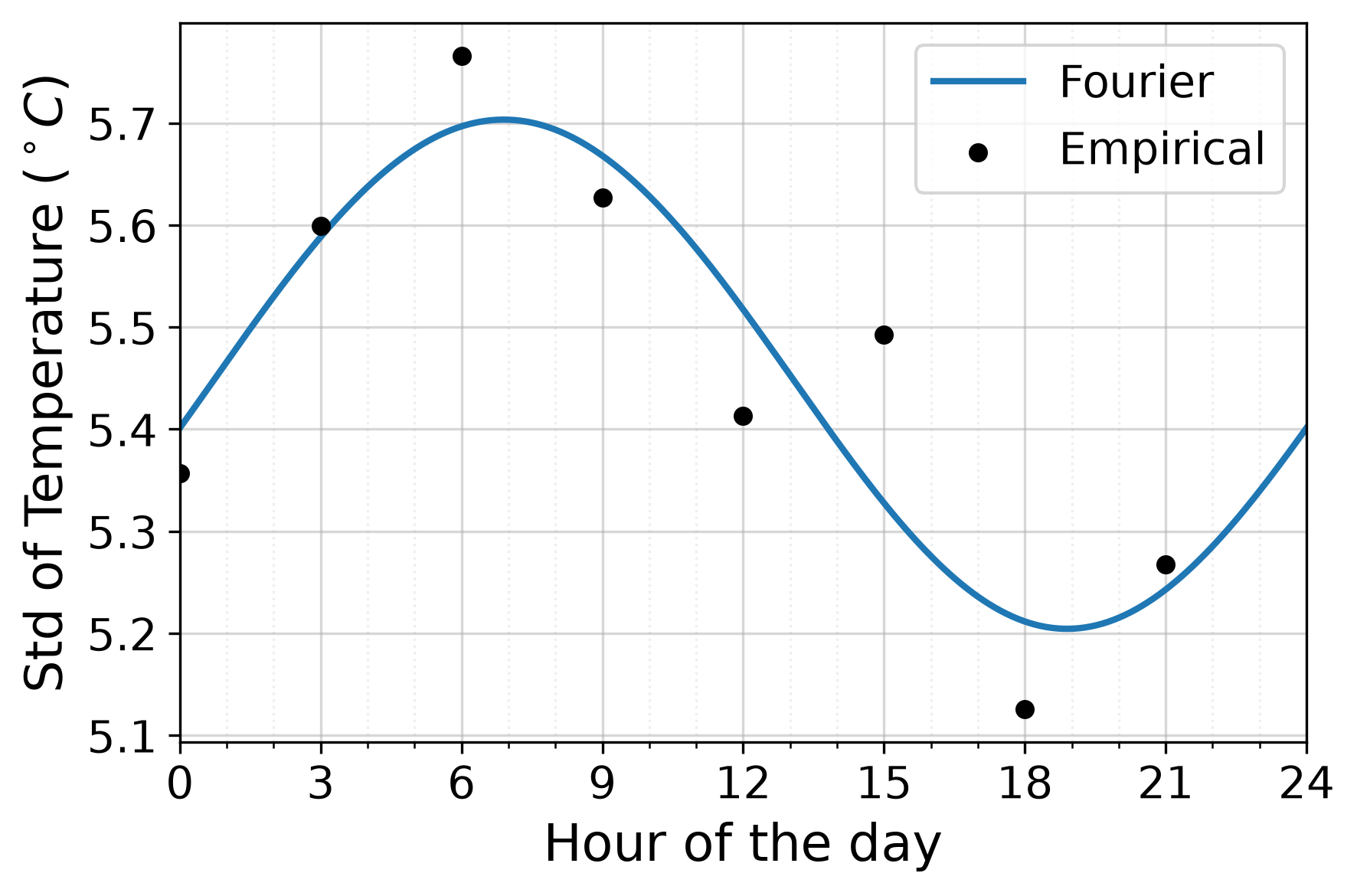}
   &            \includegraphics[width=0.45\linewidth]{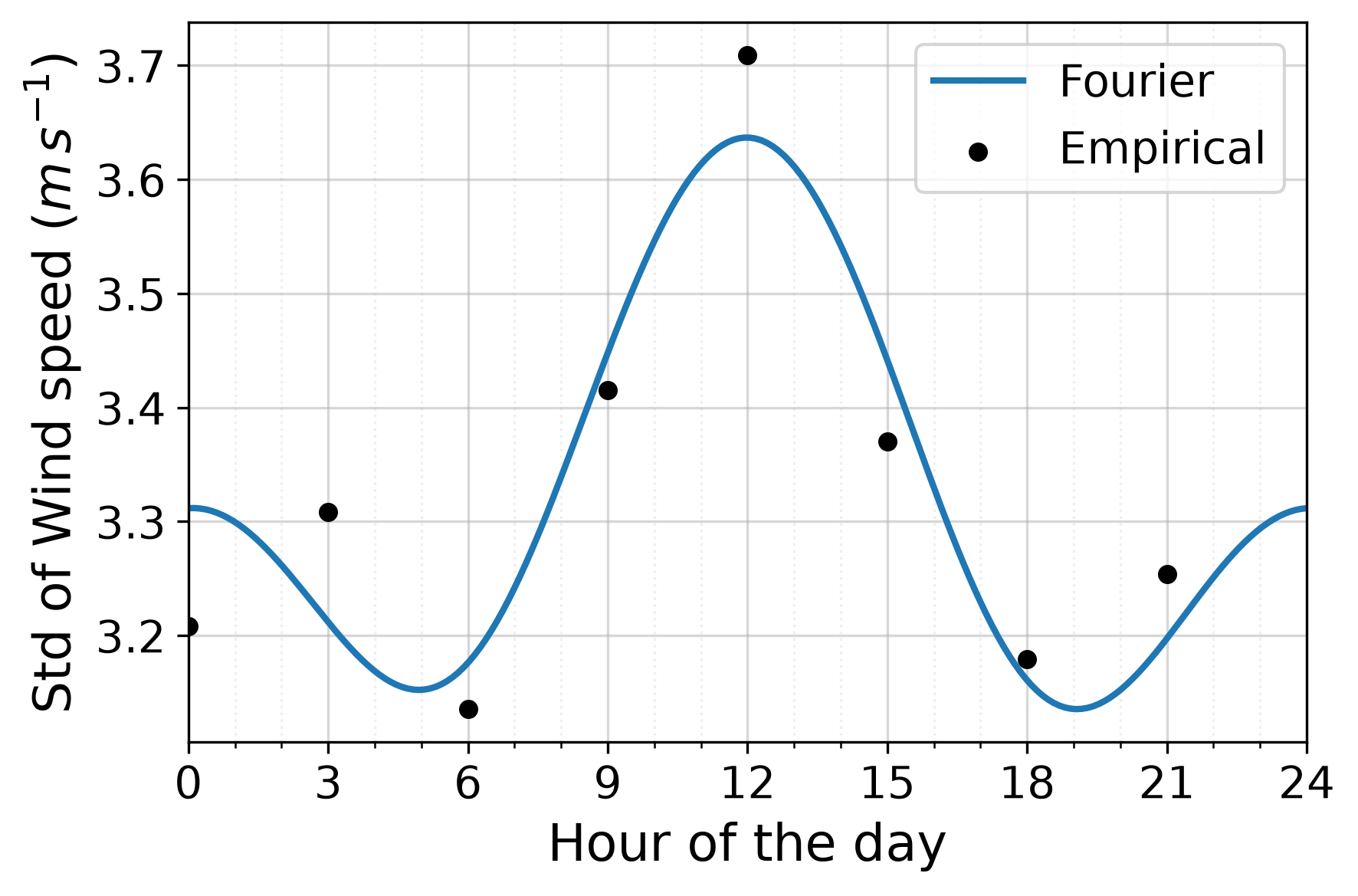}
\\
\end{tabular}
    \centering
    \caption{Estimated seasonal standard deviations for the temperature (left) and the wind speed (right). The blue curve corresponds to the Fourier estimation and the black dots to the empirical three-hourly standard deviation.}
    \label{fig:s}
\end{figure}

For $i=1,2$, we estimate the function $m_i$ by performing a least squares regression of the data $(Y_{i,t_k})_{k \geq 1}$ on the Fourier series
\begin{equation} \label{eq:fourier}
\frac{a_{0,i}}{2} + \sum_{j=1}^M \Big(a_{j,i} \cos(2\pi j t /\Delta) + b_{j,i} \sin(2\pi j t / \Delta)\Big), \quad i=1,2,
\end{equation}
evaluated at the times $(t_k)_{k}$. The number of harmonics $M$ is selected by minimising the Akaike information criterion (AIC). The estimation of $m_2$ is the same for both models, that is, for an additive or a multiplicative seasonality. The estimators of $m_1$ and $m_2$, denoted by $\hat{m}_1$ and $\hat{m}_2$, are shown in Figure~\ref{fig:m}. In the same way, we estimate the seasonalities in the variance by performing a least squares regression of the squared residuals of the first regression, $\big((Y_{i,t_k}-\hat m_i(t_k))^2\big)_k$, on a Fourier series of the form~\eqref{eq:fourier}. The number of harmonics is again chosen by minimising the AIC. The estimators of $s_1$ and $s_2$, denoted by $\hat s_1$ and $\hat s_2$, are shown in Figure~\ref{fig:s}.

\subsubsection*{Mean-reverting parameters}
\begin{figure}[H]
    \centering
    \begin{tabular}{ccc}
\includegraphics[width=0.31\linewidth]{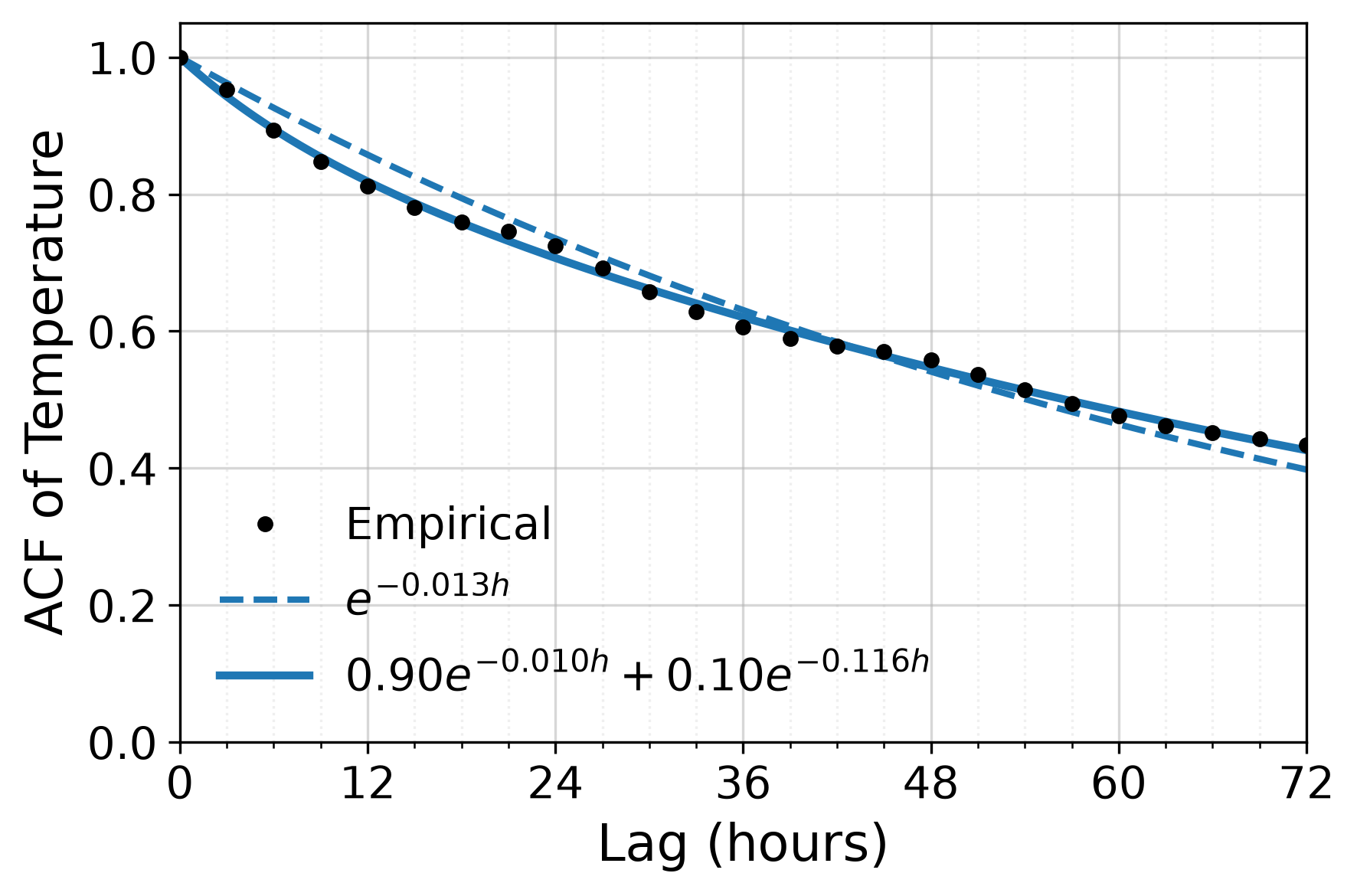}  & \includegraphics[width=0.31\linewidth]{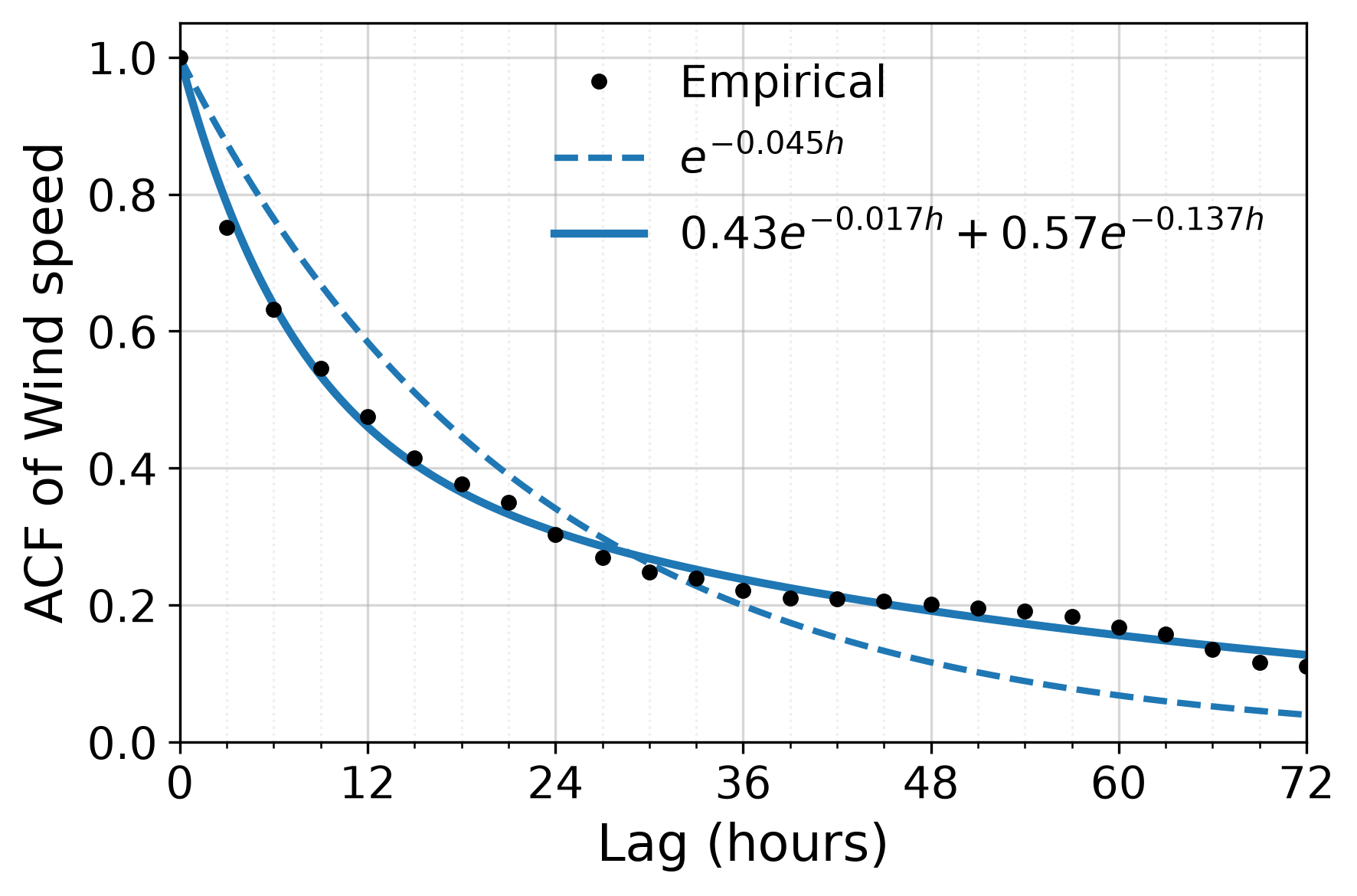} & \includegraphics[width=0.31\linewidth]{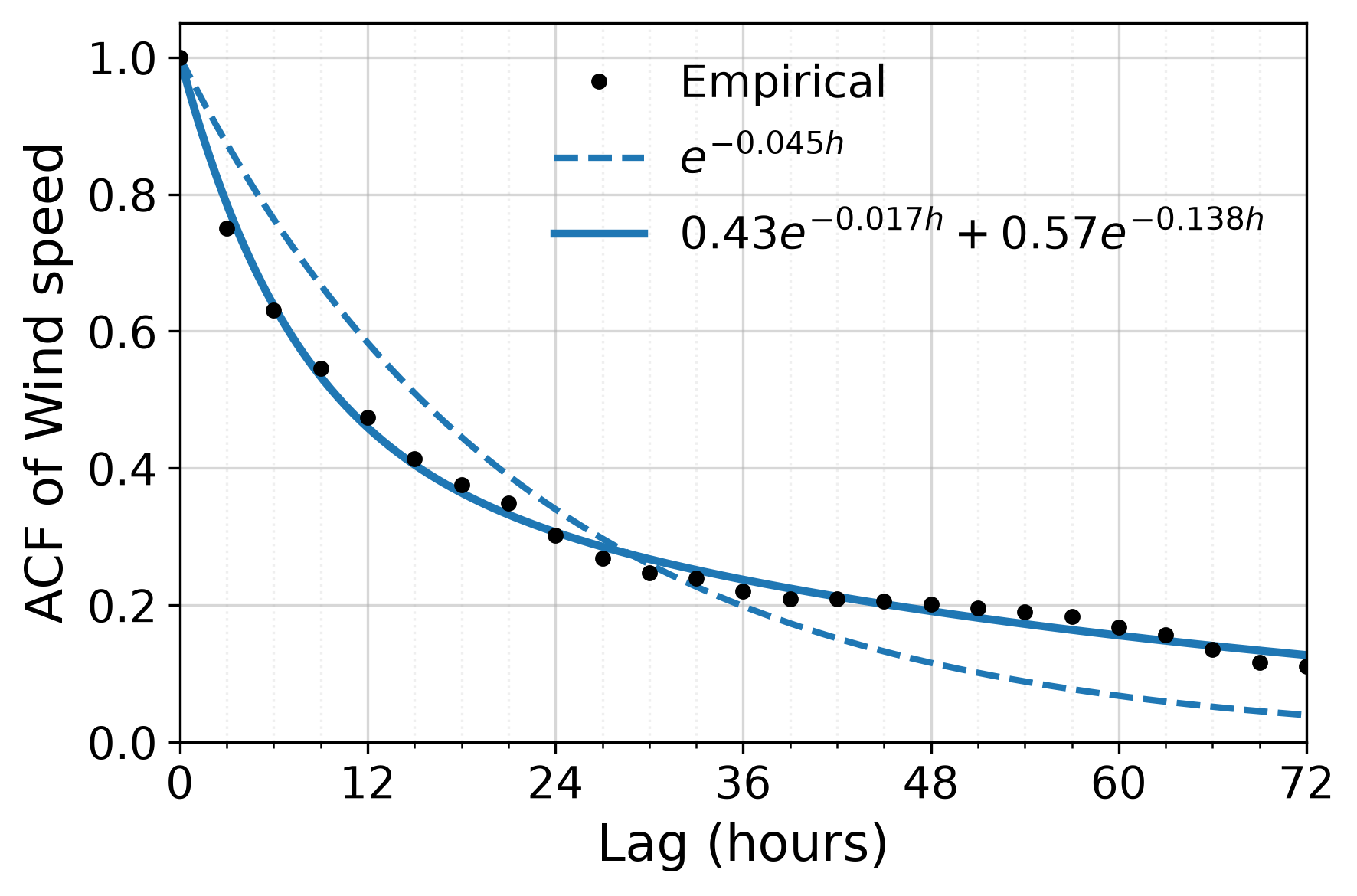} \\
    \end{tabular}
    \caption{Autocorrelation of the deseasonalised temperature in both models (left), of the deseasonalised wind speed in the OU model (center), and of the deseasonalised wind speed in the OU-CIR model (right). The black dots correspond to the empirical autocorrelation, the solid blue curve to the autocorrelation estimated with a two-factor model, and the dotted blue curve to the one estimated with a one-factor model, that is, an autocorrelation of the form $h \mapsto e^{-\alpha h}$.}
    \label{fig:acf}
\end{figure}

From now on, we assume that we have observations of $\bar{X}_{1} = X_{1} + X_{2}$ and $\bar{X}_{2} = X_{3} + X_{4}$ at times $(t_k)_{k}$, obtained by removing the estimated seasonal components. For simplicity, we assume that the processes $X_i$, $i=1,\ldots,4$, are in a stationary state, but the estimation would be exactly the same otherwise. We estimate the parameters $\alpha_i$, $i=1,\ldots,4$, by a least squares regression of the empirical autocorrelation function of $\bar{X}_{1}$ on \eqref{eq:acf1}, and of the empirical autocorrelation function of $\bar{X}_2$ on \eqref{eq:acf2}, for lags $h_k = 3k$ hours, $k=1,\ldots,24$ (between $3$ hours and $3$ days). We obtain estimates $\hat\alpha_i$ of $\alpha_i$, $i=1,\ldots,4$, as well as estimates $\hat w_i$ of $w_i$, $i=1,2$. The estimated and empirical autocorrelation functions are displayed in Figure~\ref{fig:acf}. The use of a sum of two exponential functions instead of a single one provides a better fit to the autocorrelation functions, especially for the wind speed. The two models give similar values for $\alpha_3$, $\alpha_4$, and $w_2$.

\subsubsection*{Volatility and correlation parameters}
For identifiability reasons, in the OU model, we impose that the variances of $\bar{X}_1$ and $\bar{X}_2$ are equal to $1$, leading to
\[
\frac{\sigma_1^2}{2\alpha_1} + \frac{\sigma_2^2}{2\alpha_2} = 1 \quad \text{and} \quad
\frac{\sigma_3^2}{2\alpha_3} + \frac{\sigma_4^2}{2\alpha_4} = 1.
\]
Since
\[
w_1 = \frac{\sigma_1^2 / (2 \alpha_1)}{\sigma_1^2 / (2 \alpha_1) + \sigma_2^2 / (2 \alpha_2)} \quad \text{and} \quad w_2 = \frac{\sigma_3^2 / (2 \alpha_3)}{\sigma_3^2 / (2 \alpha_3) + \sigma_4^2 / (2 \alpha_4)},
\]
we get
\begin{equation}
    \label{eq:sigmaiOU}
\sigma_1^2 = 2\alpha_1 w_1, \quad \sigma_2^2 = 2\alpha_2 (1-w_1), \quad \sigma_3^2 = 2\alpha_3 w_2, \quad \text{and} \quad \sigma_4^2 = 2\alpha_4 (1-w_2).
\end{equation}
Estimates $\hat{\sigma}_i^2$ of $\sigma_i^2$ are obtained by replacing $\alpha_i$ by $\hat{\alpha}_i$, $i=1,\ldots,4$, and $w_i$ by $\hat{w}_i$, $i=1,2$, in \eqref{eq:sigmaiOU}. We estimate $\rho$ from the equality
\[
   \mathrm{Cov}(\bar{X}_1, \bar{X}_2) = \rho \left(\frac{\sigma_1\sigma_3}{\alpha_1+ \alpha_3} + \frac{\sigma_2\sigma_4}{\alpha_2 +\alpha_4}\right),
\]
replacing the covariance by its empirical counterpart, and $\alpha_i$ and $\sigma_i$ by their estimates. If the estimate falls outside $[-1,1]$, we clip it to $-1$ or $1$ accordingly.

\medskip
In the OU-CIR model, the parameters of the OU part, $\sigma_i$ and $\alpha_i$, $i=1,2$, are estimated as in the OU model. For the CIR part, we first impose, for identifiability, the condition
\begin{equation} \label{eq:idCIR}
\mathbf{E}[X_3+X_4] = \theta_3 + \theta_4 = 1.
\end{equation}
We also have
\begin{equation}
    \label{eq:varX2}
\mathrm{Var}(\bar{X}_2) = \frac{\sigma_3^2 \theta_3}{2\alpha_3} + \frac{\sigma_4^2\theta_4}{2\alpha_4}
\end{equation}
and
\begin{equation} \label{eq:w2}
    w_2 = \frac{\sigma_3^2 \theta_3 / (2 \alpha_3)}{\sigma_3^2 \theta_3 / (2 \alpha_3) + \sigma_4^2 \theta_4 / (2 \alpha_4)}.
\end{equation}
We have four parameters to estimate, $\sigma_3$, $\sigma_4$, $\theta_3$, and $\theta_4$, but only three equations to identify them, so the parameters cannot be identified at this stage. The stationary distribution of each process $X_i$, $i=3,4$, is a Gamma law with shape $\frac{2\alpha_i \theta_i}{\sigma_i^2}$ and scale $\frac{\sigma_i^2}{2 \alpha_i}$. We consider the constraint
\begin{equation} \label{eq:parci}
\frac{\sigma_3^2}{2 \alpha_3} = \frac{\sigma_4^2}{2\alpha_4},
\end{equation}
which ensures that the sum $X_3 + X_4$ remains Gamma distributed, with shape $\frac{2\alpha_3 \theta_3}{\sigma_3^2} + \frac{2\alpha_4 \theta_4}{\sigma_4^2}$ and scale $\frac{\sigma_3^2}{2 \alpha_3}$. It is then possible to estimate $\sigma_3$, $\sigma_4$, $\theta_3$, and $\theta_4$ from Equations~\eqref{eq:idCIR} to \eqref{eq:parci}: we replace $\alpha_3$, $\alpha_4$, and $w_2$ by their estimates $\hat{\alpha}_3$, $\hat{\alpha}_4$, and $\hat{w}_2$, replace $\mathrm{Var}(\bar{X}_2)$ by its empirical counterpart, and solve the resulting system for these four parameters. This simple additional constraint is sufficient for our case study, but other approaches could be considered, such as introducing higher-order moments.

\begin{figure}[H]
    \centering
    \begin{tabular}{ccc}
       \includegraphics[width=0.31\linewidth]{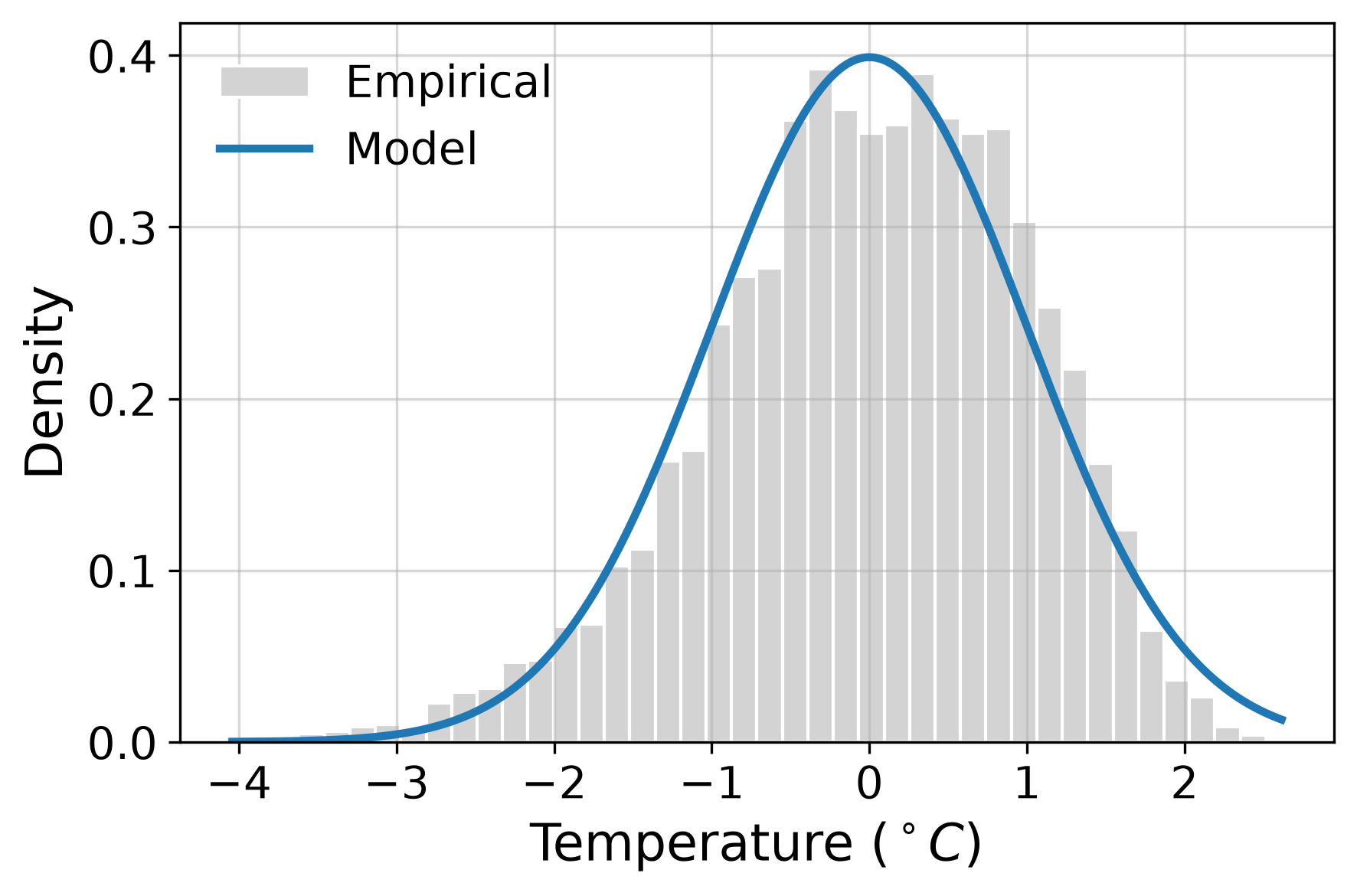}
      &         \includegraphics[width=0.31\linewidth]{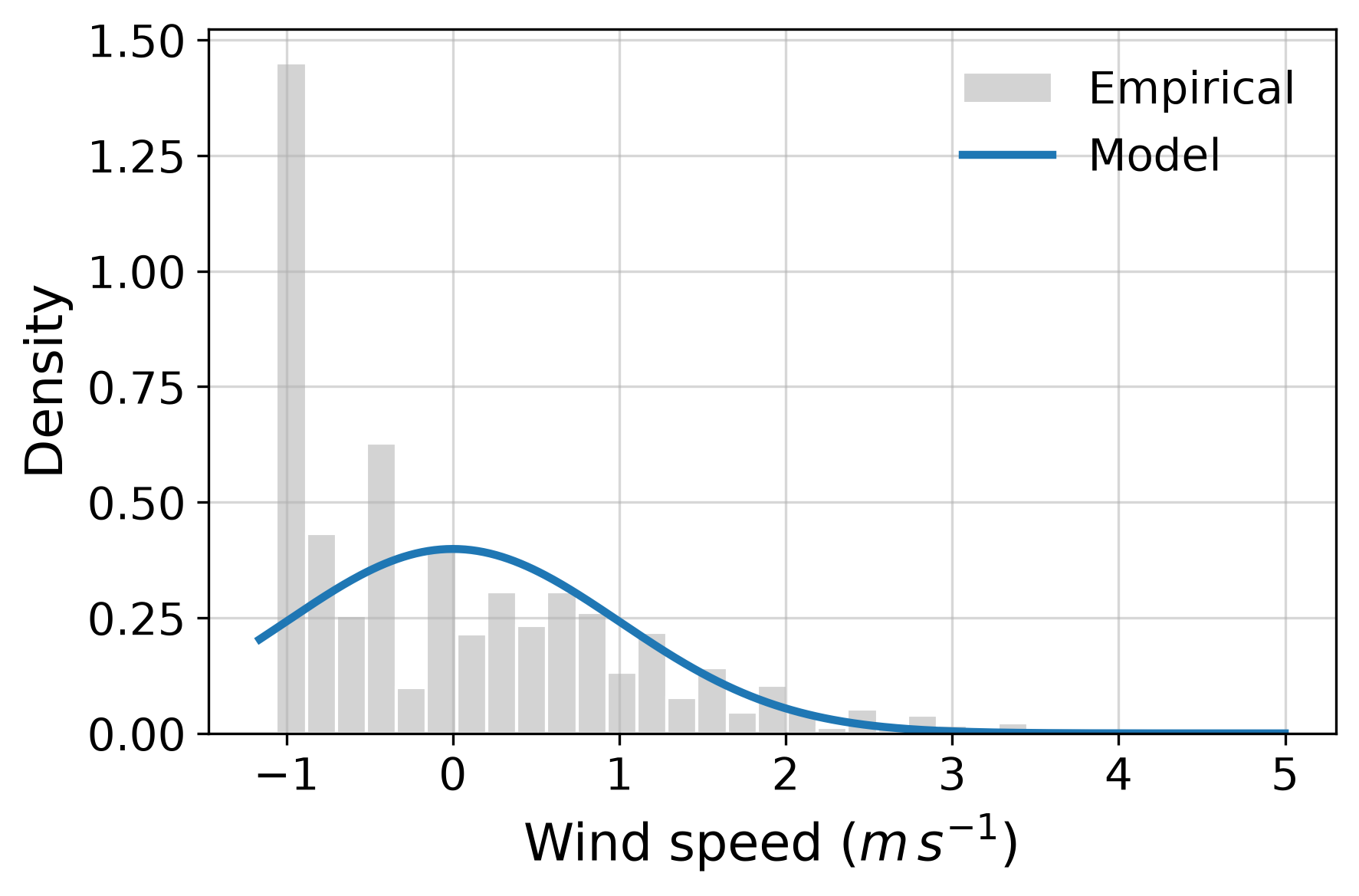} &        \includegraphics[width=0.31\linewidth]{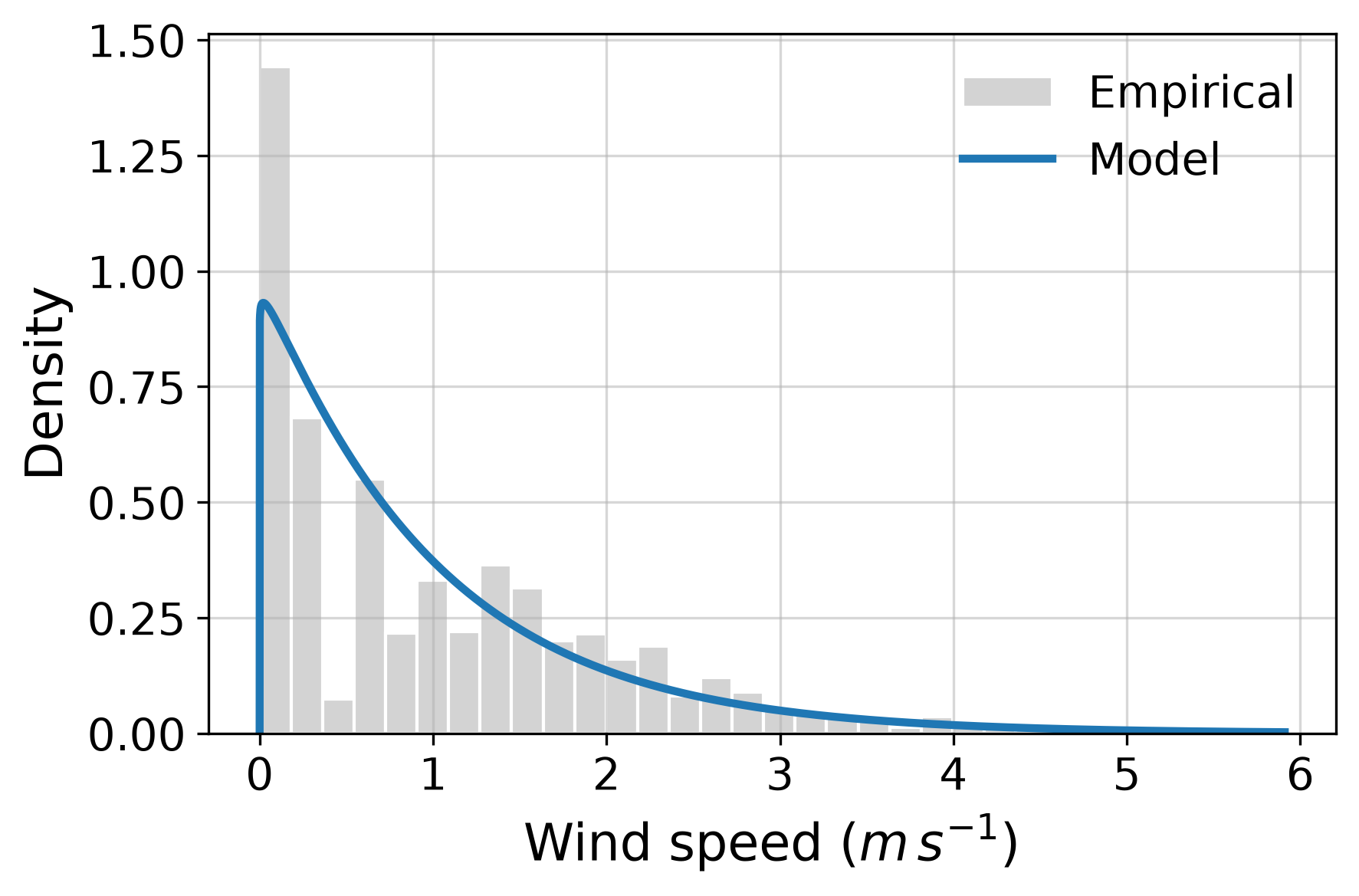}\\
    \end{tabular}
    \caption{Empirical (grey histogram) and theoretical (solid blue line) stationary distributions of the residuals $\bar{X}_1$ and $\bar{X}_2$. Left: temperature in both models. Center: wind speed in the OU model. Right: wind speed in the OU-CIR model.}
    \label{fig:stat_dist}
\end{figure}

\medskip
The different estimated stationary distributions are shown in Figure~\ref{fig:stat_dist}, together with the empirical ones. The stationary distribution of $\bar{X}_1$ is Gaussian in both models, while that of $\bar{X}_2$ is Gaussian in the OU model and Gamma in the OU-CIR model. The OU model fits the temperature data well, with a distribution close to a Gaussian one, which is not the case for the wind speed data, where the use of a CIR model improves the fit.

\subsection{Projection of the parameters in the future}
The parameters estimated previously remain valid if the distribution of the data does not evolve between the historical period and the future period. Otherwise, the parameters can be updated to account for the evolution of the distribution from one period to the other, by fitting them to the aggregated data available over the period of disaggregation. The models are assumed to be the same, but with different parameters, which we denote in the same way with a superscript $f$. We now have access to the data $(Y^{\Delta}_{1,k}, Y^{\Delta}_{2,k})_k$, with
\[
Y_{i,k}^{\Delta} = \frac{1}{l}\sum_{r=1}^l Y_{i,(k-1)\Delta + r\delta}, \quad i=1,2.
\]
It is no longer possible to remove the intraday cycles.

\subsubsection{The OU model} We have
\[
\mathbf{E}\big[Y_{i,k}^{\Delta}\big] = \frac{a_{0,i}^f}{2}, \quad i=1,2.
\]
In the function $m_i$, we can update the parameter $\frac{a_{0,i}}{2}$ by replacing it with the empirical average of the new data. This is equivalent to translating the intraday cycle by the difference between the expectation in the estimation dataset and that in the new one. We also have the variances
\begin{equation} \label{eq:var1f}
\begin{split}
\mathrm{Var}(Y_1^{\Delta}) &= \left( \frac{(\sigma^f_1)^2}{2\alpha_1^f} + \frac{(\sigma^f_2)^2}{2\alpha_2^f} \right)  \\
&\times \frac{1}{l^2} \sum_{r_1,r_2=1}^{l} s^f_1(t_{r_1\delta})\, s^f_1(t_{r_2\delta}) \left( w_1^f e^{-\alpha_1^f |t_{r_1\delta}-t_{r_2\delta}|} + (1-w_1^f)\, e^{-\alpha_2^f |t_{r_1\delta}-t_{r_2\delta}|} \right)
\end{split}
\end{equation}
and
\begin{equation} \label{eq:var2f}
\begin{split}
\mathrm{Var}(Y_2^{\Delta}) &= \left( \frac{(\sigma^f_3)^2}{2\alpha_3^f} + \frac{(\sigma^f_4)^2}{2\alpha_4^f} \right)  \\&\times \frac{1}{l^2}\sum_{r_1,r_2=1}^{l} s^f_2(t_{r_1\delta})\, s^f_2(t_{r_2\delta}) \left( w_2^f e^{-\alpha_3^f |t_{r_1\delta}-t_{r_2\delta}|} + (1-w_2^f)\, e^{-\alpha_4^f |t_{r_1\delta}-t_{r_2\delta}|} \right).
\end{split}
\end{equation}

Since the autocorrelation at the three-hourly scale is no longer available, we assume that it remains the same, which implies $\alpha_i^f = \alpha_i$ for $i=1,\ldots,4$ and $w_i^f = w_i$ for $i=1,2$. It would be difficult to extract information on the coefficients $\alpha_i$ from the autocorrelation of the daily data, especially for the short-term components $\alpha_2$ and $\alpha_4$, since their associated half-lives are between 2 and 3 hours. A change in the variance of $Y_1^{\Delta}$ can come either from $\frac{(\sigma^f_1)^2}{2\alpha_1^f} + \frac{(\sigma^f_2)^2}{2\alpha_2^f}$ or from $s^f_1$, and it is not possible to distinguish between the two of them. We arbitrarily assume that $s_i^f = s_i$ for $i=1,2$ and that the change in the variance comes from the parameters $\sigma_i$, with $\sigma_i^f = \sqrt{c_1}\, \sigma_i$ for $i=1,2$ and $\sigma_i^f = \sqrt{c_2}\, \sigma_i$ for $i=3,4$, where $c_1 > 0$ and $c_2 > 0$. The constants $c_1$ and $c_2$ are estimated by replacing the variances in~\eqref{eq:var1f} and~\eqref{eq:var2f} by their empirical counterparts. They represent the ratios between the variances of the daily data in the new dataset and in the previous one. Assuming instead that the intraday cycles $s_1$ and $s_2$ of the standard deviations evolve multiplicatively would lead to a similar result. Finally, to update the correlation parameter $\rho$, we use
\[
\begin{split}
\mathrm{Cov}(Y_1^{\Delta}, Y_2^{\Delta}) &= \frac{\rho^f \sigma_1^f \sigma_3^f}{l^2(\alpha_1^f + \alpha_3^f)}\sum_{r_1,r_2=1}^{l} s^f_1(t_{r_1\delta})\, s^f_2(t_{r_2\delta}) f(\alpha^f_1,\alpha^f_3,t_{r1\delta},t_{r_2\delta}) \\
&+ \frac{\rho^f \sigma_2^f \sigma_4^f}{l^2(\alpha_2^f + \alpha_4^f)}\sum_{r_1,r_2=1}^{l} s^f_1(t_{r_1\delta})\, s^f_2(t_{r_2\delta}) f(\alpha^f_2,\alpha^f_4,t_{r1\delta},t_{r_2\delta})
\end{split}
\]
with 
\[
f(\alpha, \beta, s,t) = \exp\big(-\alpha s - \beta t + (\alpha + \beta)\,(t \wedge s)\big),
\]
and we replace the covariance by its empirical counterpart. If needed, we clip the estimate of $\rho^{f}$ to -1 or 1. 
\subsubsection*{The OU-CIR model}
The estimation of the parameters associated with $Y_1$ remains the same, and that of the parameters associated with $Y_2$ is similar. We use
\begin{equation} \label{eq:meanf}
\mathbf{E}[Y_2^{\Delta}] = \frac{a_{0,2}^f}{2}\,(\theta_3^f + \theta_4^f).
\end{equation}
We assume $a_{0,2}^f = a_{0,2}$ and $\theta_i^f = \kappa\, \theta_i$ for $i=3,4$, with $\kappa > 0$, and we estimate $\kappa$ by replacing the mean by its empirical counterpart in~\eqref{eq:meanf}. This corresponds to a multiplicative correction of the mean. We also use
\begin{equation} \label{eq:varfcir}
\begin{split}
\mathrm{Var}(Y_2^{\Delta}) = &\Big( \frac{\theta_3^f (\sigma^f_3)^2}{2\alpha_3^f} + \frac{\theta_4^f (\sigma^f_4)^2}{2\alpha_4^f} \Big)\\
&\times \frac{1}{l^2} \sum_{r_1,r_2=1}^{l} m_2^f(t_{r_1\delta})\, m_2^f(t_{r_2\delta}) \left( w_2^f e^{-\alpha_3^f |t_{r_1\delta}-t_{r_2\delta}|} + (1-w_2^f)\, e^{-\alpha_4^f |t_{r_1\delta}-t_{r_2\delta}|} \right),
\end{split}
\end{equation}
and we assume $\sigma^f_i = \sqrt{c_2}\, \sigma_i$ for $i=3,4$, with $c_2 > 0$. We estimate $c_2$ from~\eqref{eq:varfcir}, using the empirical variance of the daily data. There are of course other ways to update the parameters or to improve this estimation.

\begin{figure}[H]
    \centering
    \begin{tabular}{ccc}
       \includegraphics[width=0.31\linewidth]{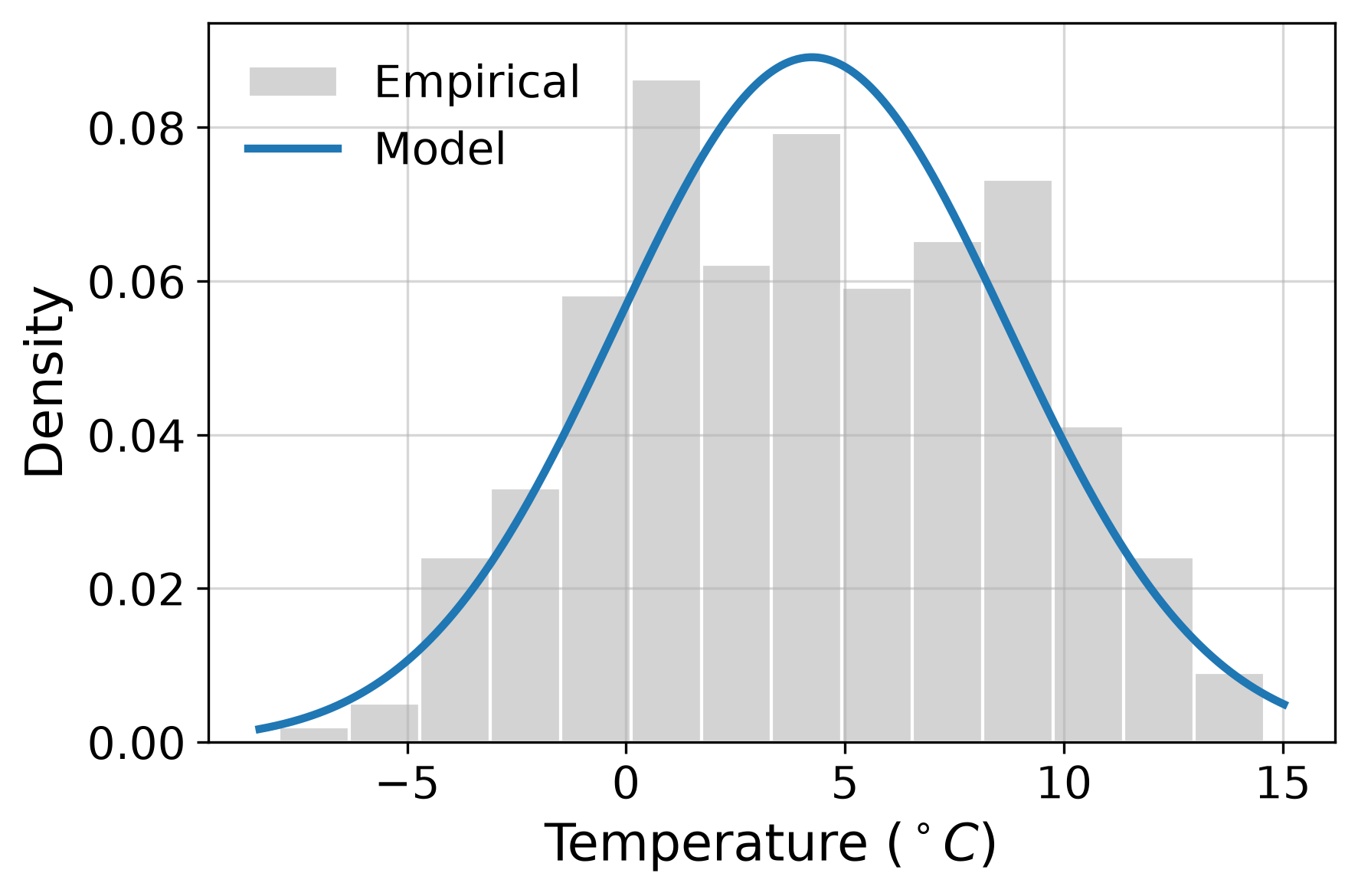}
      &         \includegraphics[width=0.31\linewidth]{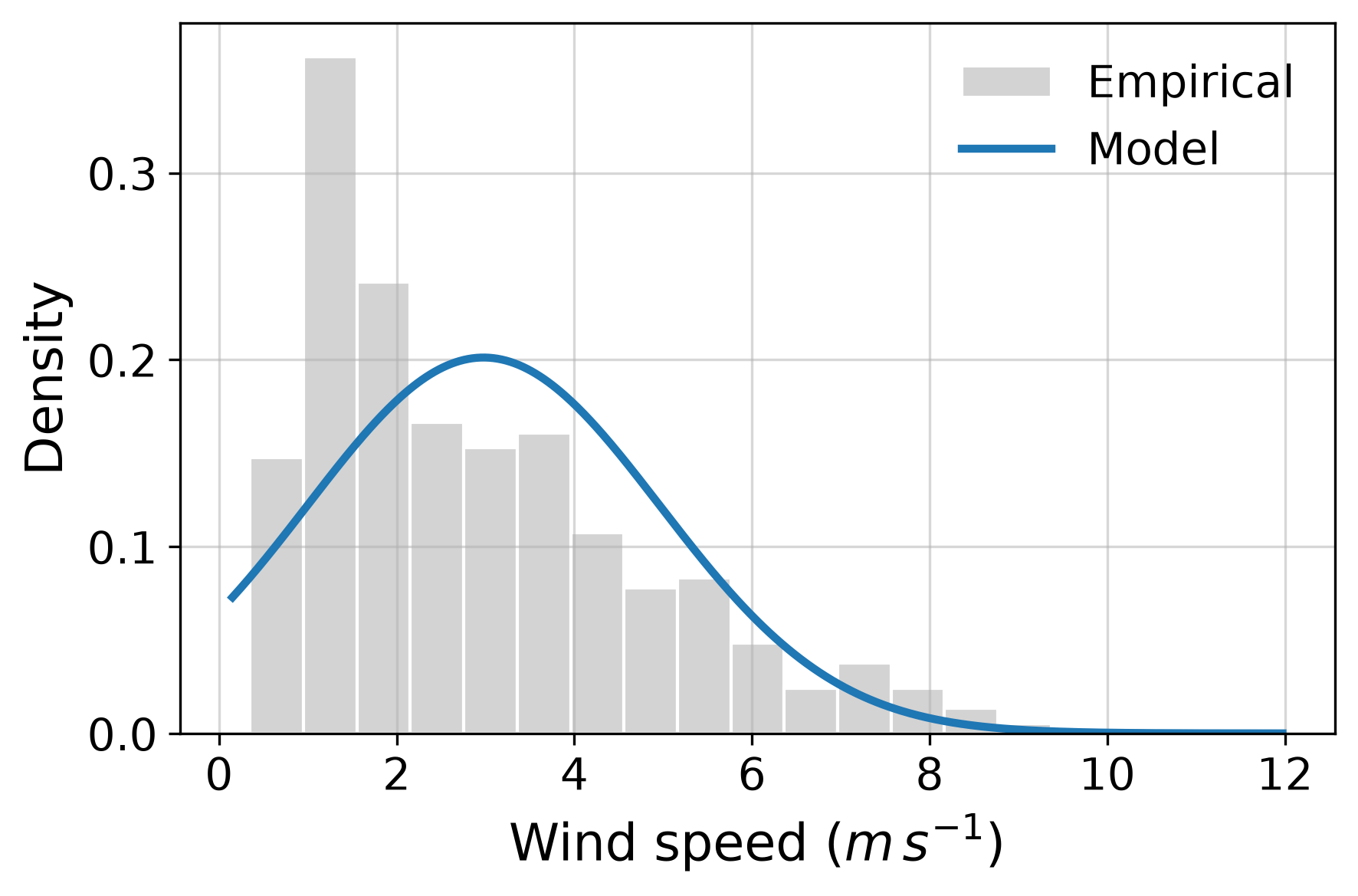} &        \includegraphics[width=0.31\linewidth]{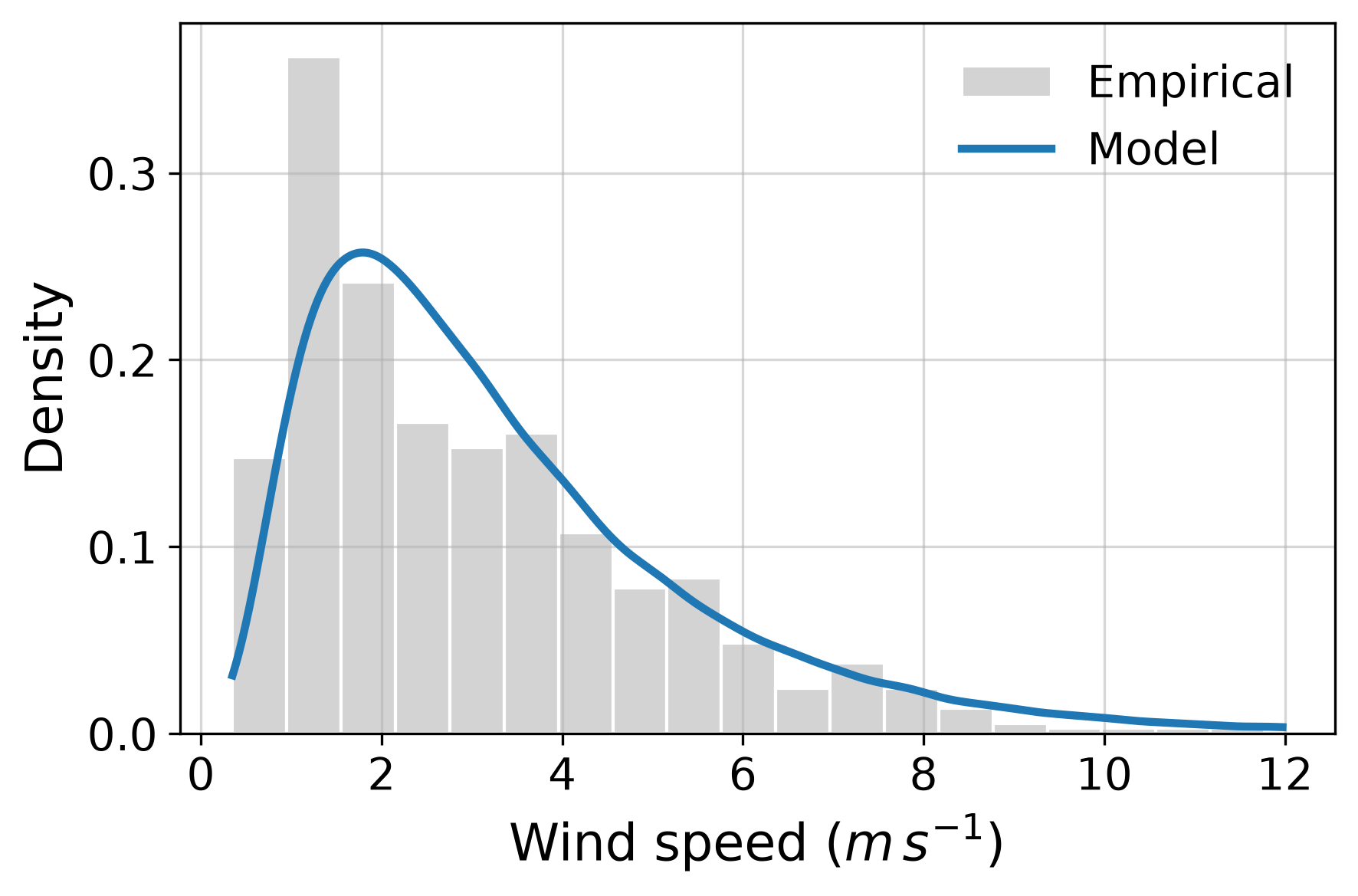}\\
    \end{tabular}
    \caption{Empirical (grey histogram) and theoretical (solid blue line) stationary distributions of the residuals $\bar{X}_1$ and $\bar{X}_2$. Left: temperature in both models. Center: wind speed in the OU model. Right: wind speed in the OU-CIR model. In the OU-CIR model, to get the distribution of the daily wind speed, we perform 100,000 simulations of daily data using~\cite[Section 3]{alfonsi2015} and estimate the distribution with a Gaussian kernel, the bandwidth being chosen according to the method of~\cite{scott2005}.}
    \label{fig:stat_dist_future}
\end{figure}

\medskip
The different empirical and estimated distributions of the daily data in the future period are shown in Figure~\ref{fig:stat_dist_future}. As for the hourly data, the Gaussian distribution with updated parameters fits the daily temperature data well, but not the wind speed data, for which the CIR model improves the fit.

\section{Temporal downscaling: application to wind power production}
\label{sec:application}

In this section, we perform the temporal downscaling of the daily temperature and wind speed data in January at Clermont-Ferrand during the future period, at a three-hourly time resolution, and compare the simulations with the true subdaily data. We consider both models, the OU and the OU-CIR models, and compare them with the KNN method of~\cite{benseddik2026}, which uses, for the computation of the nearest neighbours, the daily value of the data as well as the last value of the previous day. The KNN method is used in a bivariate setting, considering both the temperature and the wind speed data. To compute the nearest neighbours, we first rescale the daily data and the last value of the previous day by subtracting their empirical mean and dividing by their standard deviation. We consider the version called stochastic in~\cite{benseddik2026}, that is, with $K=25 \approx \sqrt{620} > 1$, where 620 is the number of daily data. The results are similar when considering the deterministic version with $K=1$. For the OU processes, the seasonality function $m(t)$ enters the daily constraint, and the standard deviation $s(t)$ enters the weights $W$ of the linear constraint. For the CIR model, only $m(t)$ is present, and it enters the weights $W$. Also, for the OU model, we constrain the wind speed to be positive, using the algorithm of~\cite{botev2017} for conditional simulation of Gaussian random variables under linear constraints, that we combine with the result of Proposition~\ref{prop:bridge_multi}.

\begin{remark}
Hourly data are available for the future period 2006-2025, but not for the past period 1950-1969. In this setting, we could estimate the models on 3-hourly data over the historical period and simulate hourly data over the future period. However, since we want to compare our method with the KNN algorithm, which can only produce 3-hourly data from a 3-hourly dataset, we do not consider this setting. The frequency of the data over the historical period does not limit the frequency of the temporal downscaling assuming that the model remains valid for finer timescales, which is an advantage of our method.
\end{remark}

\begin{figure}[H]
    \centering
    \begin{tabular}{c}
             \includegraphics[width=0.9\linewidth]{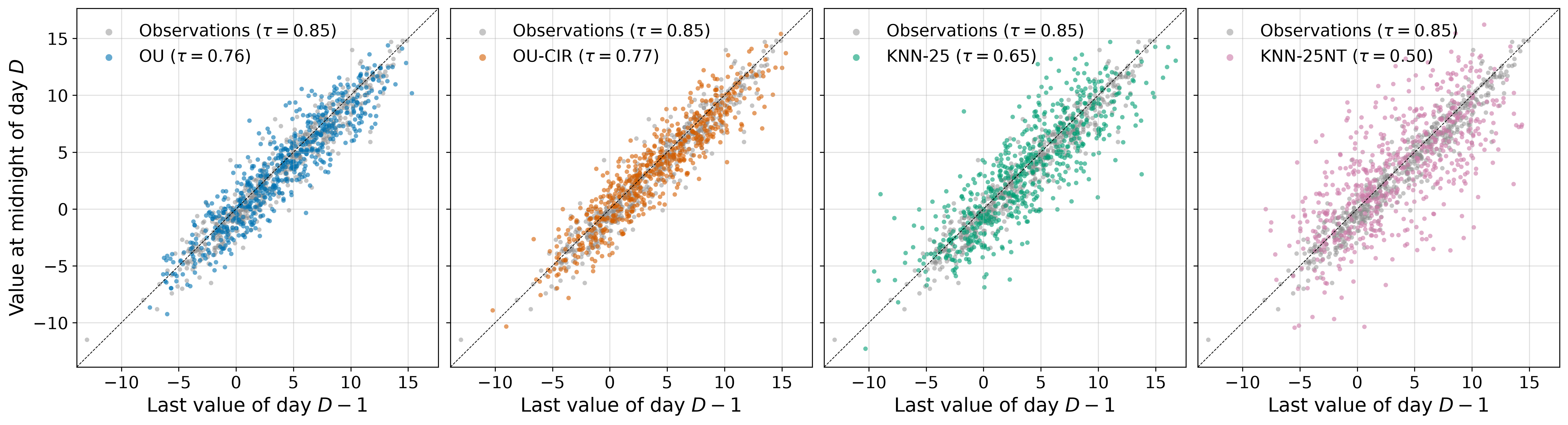}
  \\
             \includegraphics[width=0.9\linewidth]{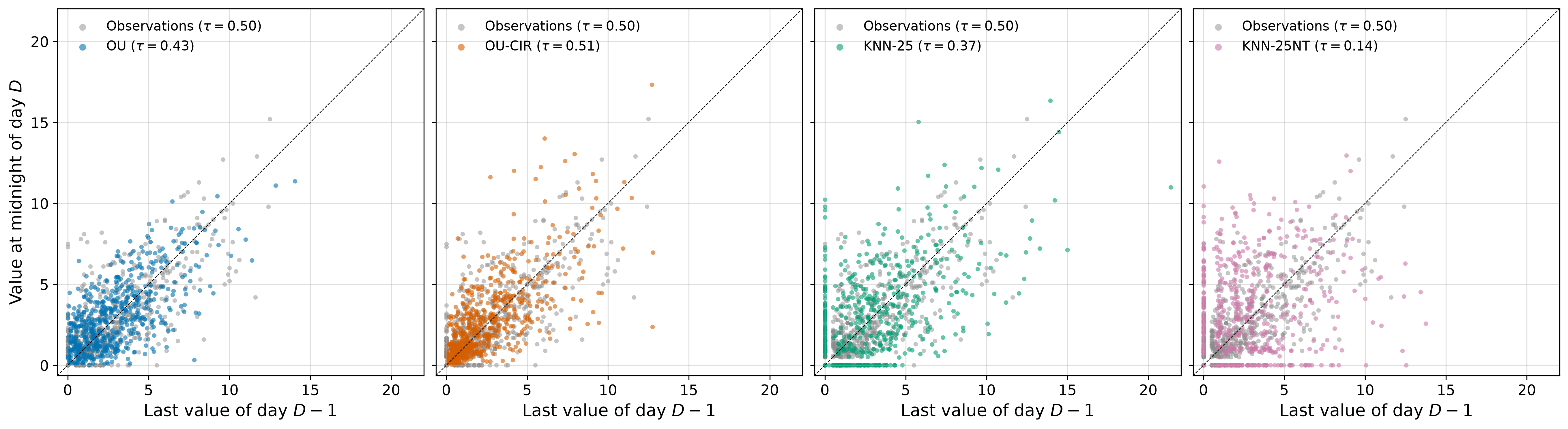}
    \end{tabular}
\caption{Temperature (top) and wind speed (bottom) at midnight against temperature and wind speed at 9 p.m. the previous day, for the observations and for the data simulated with the OU model, the OU-CIR model, the KNN method (KNN-25), and the KNN method without taking into account the last value of the previous day (KNN-25NT), for one simulation. Kendall's $\tau$ is given in the legend.}
    \label{fig:transition}
\end{figure}

\medskip
First, we notice that the issue noted by~\cite{benseddik2026} is present: over 100 simulations, only 336 distinct daily cycles per simulation are used on average when projecting the cycles onto the future period with the KNN algorithm, while 620 cycles are available. In Figure~\ref{fig:transition}, we show for the different methods the simulated and the observed data at midnight, compared to the one at 9p.m. the day before. We also consider the KNN algorithm without taking into account the last hour of the day before in the distance. We see that using the last hour of the previous day greatly improves the transition from one day to the next in the KNN algorithm, as already shown in~\cite{benseddik2026}. Both the OU and OU-CIR models also represent this transition well, and improve on it, as their Kendall's $\tau$ is closer to that of the observations.

\subsection{Temperature and wind speed three-hourly distribution} 
\begin{figure}[H]
    \centering
    \includegraphics[width=\linewidth]{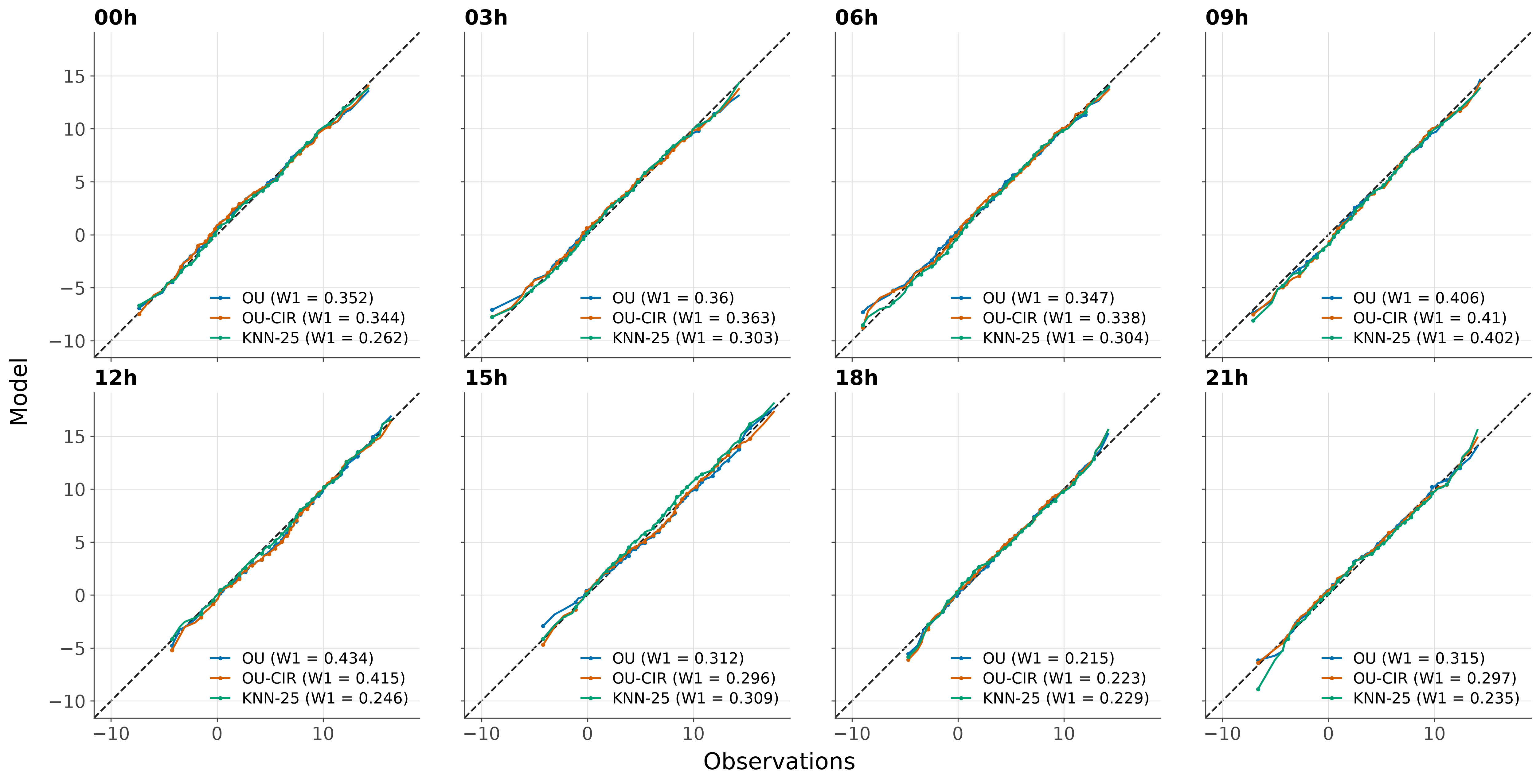} 
    \caption{Quantile-quantile plots of one simulation per method against the observations for the temperature, for each hour. The legend gives the 1-Wasserstein distance between the simulated data and the observations at that hour, averaged over 100 simulations.}
    \label{fig:qqplots_t}
\end{figure}

\begin{figure}[H]
    \centering
    \includegraphics[width=\linewidth]{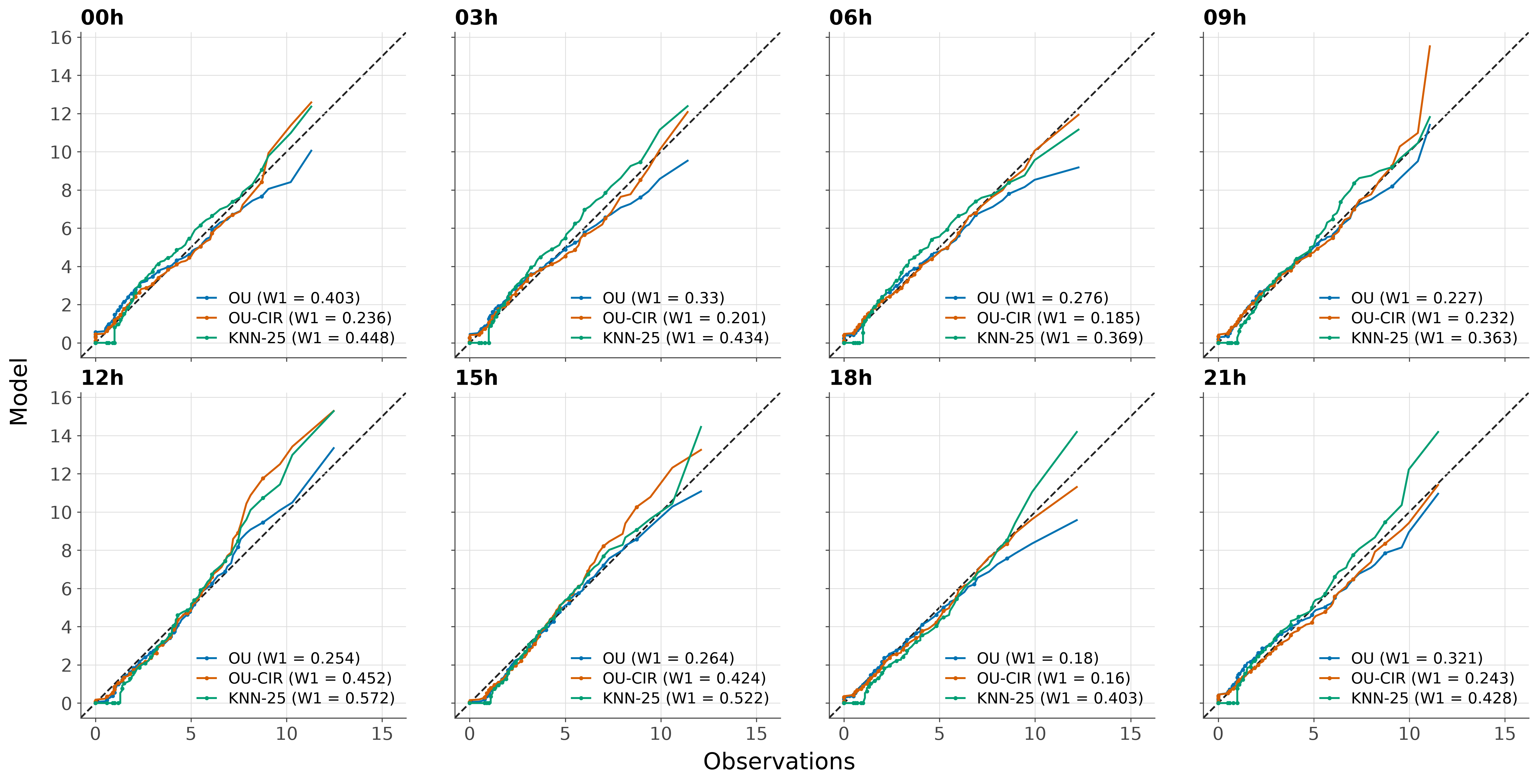} 
    \caption{Quantile-quantile plots of one simulation per method against the observations for the wind speed, for each hour. The legend gives the 1-Wasserstein distance between the simulated data and the observations at that hour, averaged over 100 simulations.}
    \label{fig:qqplots_ff}
\end{figure}

In this section, we compare the performance of the different methods on the distributions of the three-hourly temperature and wind speed of one simulation, which needs to be the same as that of the observations. We provide quantile-quantile plot for one simulation per method against the three-hourly data, for each hour, for the temperature in Figure~\ref{fig:qqplots_t}, and for the wind speed in Figure~\ref{fig:qqplots_ff}. We also provide the empirical 1-Wasserstein distance between the simulated data and the observations, averaged over 100 simulations, which is equal to the $L^1([0, 1])$ distance between the two quantile functions associated with the two distributions. Concerning the temperature, the KNN algorithm is slightly better than the two others, but this depends on the hour, and the different methods seem to represent well the distribution of the data. OU and OU-CIR models give similar results. Concerning the wind speed, the OU and OU-CIR models are better than the KNN algorithm for every hour, and the OU-CIR model improves the distribution compared to the OU model, except for hours 9, 12, and 15. 

\begin{figure}[H]
    \centering
    \includegraphics[width=\linewidth]{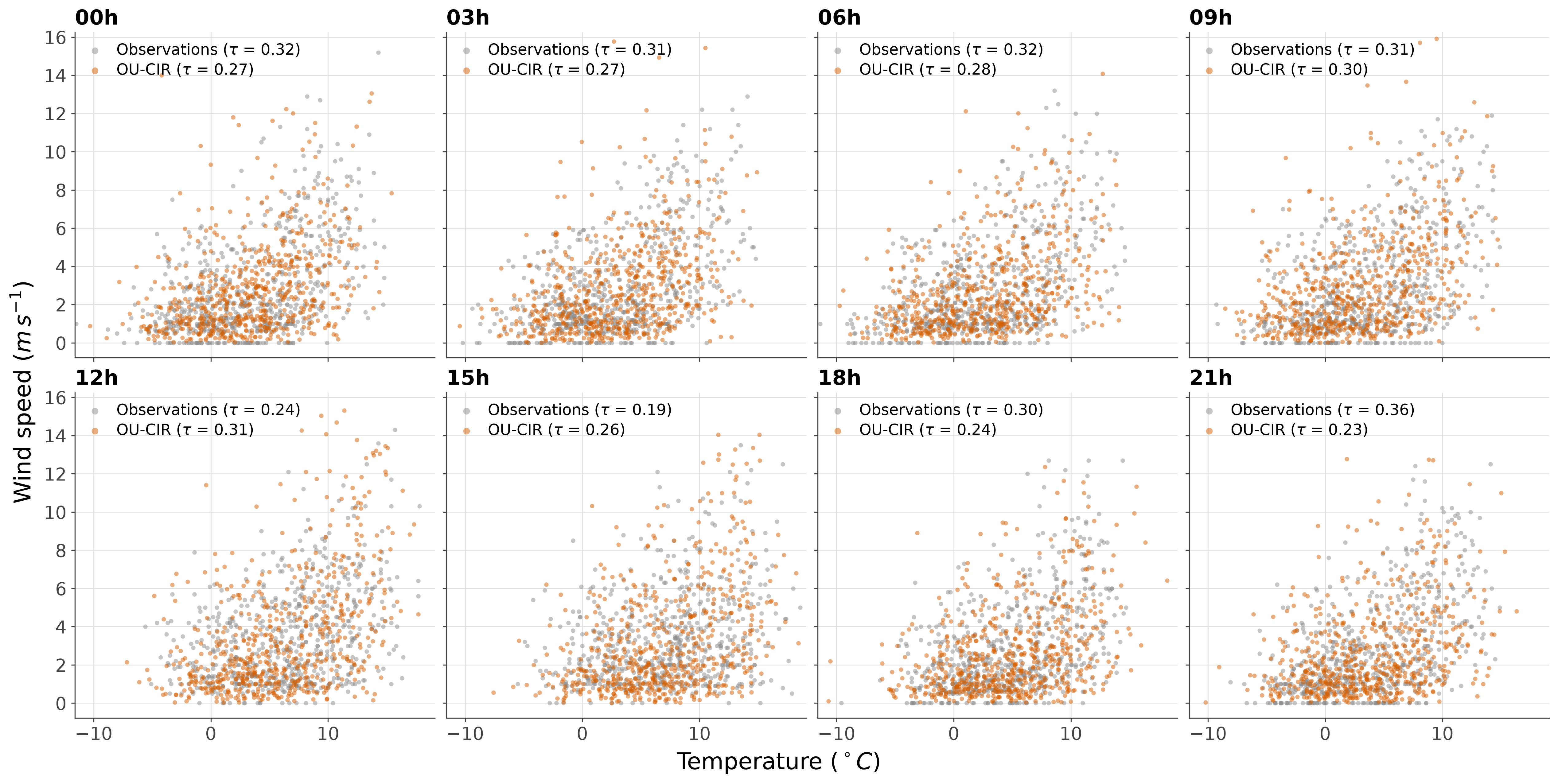}
    \caption{Temperature against wind speed, for the observations and for the data simulated with the OU-CIR model, for one simulation. Kendall's $\tau$ is given in the legend.}
    \label{fig:depoucir}
\end{figure}

\medskip
We also look at the dependence between temperature and wind speed hour by hour, see Figure~\ref{fig:depoucir} for the OU-CIR model. While in the model, the processes associated with temperature and wind speed are independent, it succeeds in reproducing the dependence between the two variables, because of the conditioning on the daily variables, which are dependent. The two other models give similar results.


\subsection{Wind power production}
While the diagnostics on the climatic variables are important, they are not sufficient, since our final goal is to simulate wind power production in a future climate, which depends non-linearly on the two variables. To compute wind power production from temperature and wind speed, we use the approximate cubic power curve model provided in~\cite[Section~3.4]{carrillo2013}. The power as a function of the wind speed $v$ is given by
\[
p(v) =
\begin{cases}
0 & v < v_{ci} \ \text{ or } \ v > v_{co}, \\
\frac{1}{2}\rho A C_{p,\text{max}}v^3 & v_{ci} \leq v < v_r, \\
P_r & v_r \leq v \leq v_{co},
\end{cases}
\]
where $A$ is the rotor area in $\mathrm{m}^2$, $v_{ci}$ is the cut-in wind speed in $\mathrm{m\,s^{-1}}$, $v_{co}$ is the cut-out wind speed in $\mathrm{m\,s^{-1}}$, $v_r$ is the rated wind speed in $\mathrm{m\,s^{-1}}$, $P_r$ is the rated power in W, and $C_{p,\text{max}}$ is the maximum value of the effective power coefficient. We consider the parameters of the Vestas 112/3000 wind turbine provided in~\cite[Table~8]{carrillo2013}. The air density $\rho$ depends on the temperature through the relation
\[
\rho = \frac{p}{RT},
\]
where $p=1013.25$ mb is the pressure, $R=287$ $\mathrm{J\,kg^{-1}\,K^{-1}}$ is the specific gas constant for dry air, and $T$ is the temperature in kelvins, see~\cite{macleod2018}. The turbine operates between $T=-20^\circ$C and $T=40^\circ$C. In the following, the production is normalised by the rated power $P_r$.

\begin{figure}[H]
    \centering
    \includegraphics[width=0.4\linewidth]{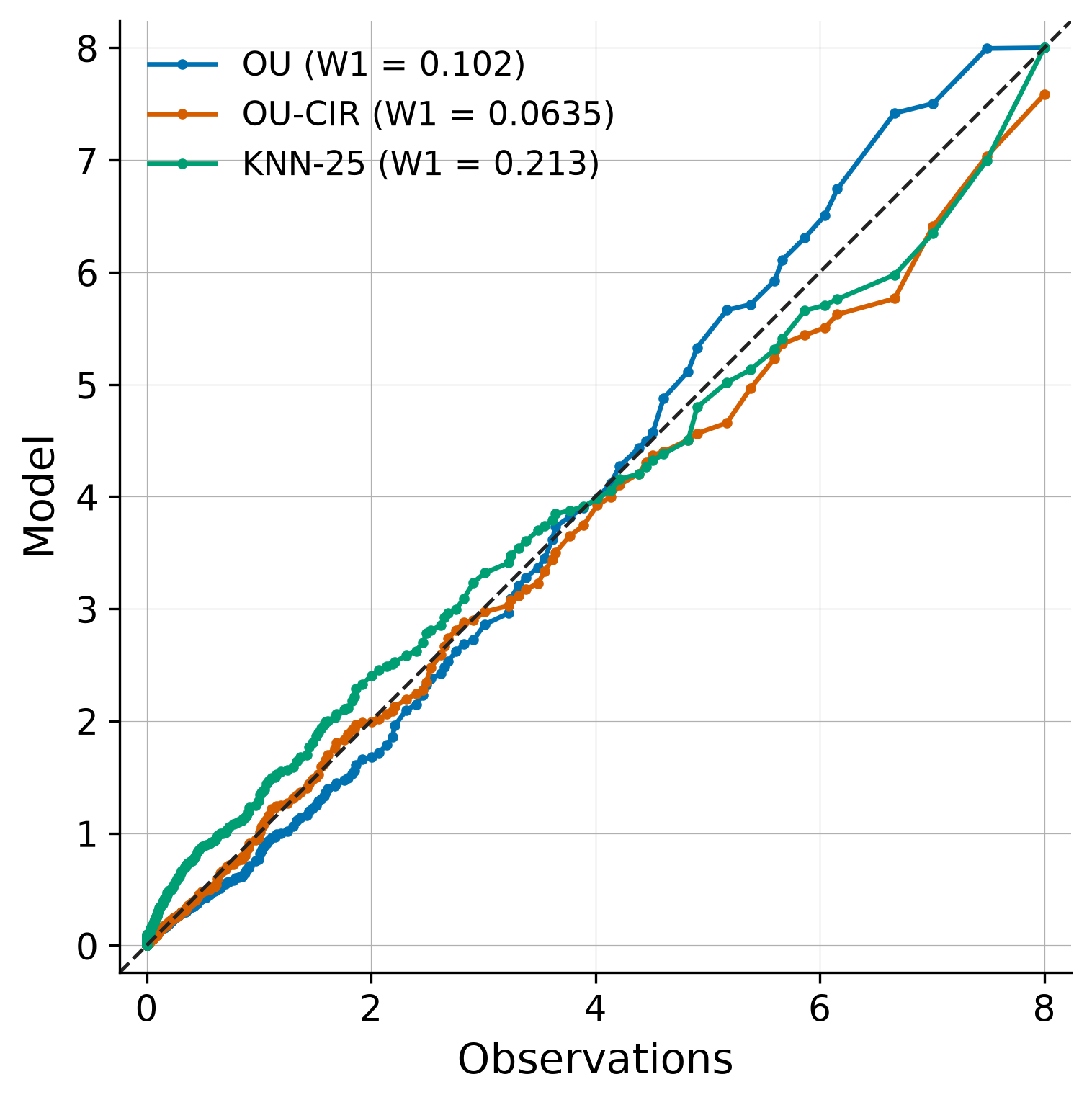} \\
    \caption{Quantile-quantile plots of one simulation per method against the observations for the average daily wind production. The legend gives the 1-Wasserstein distance between the simulated data and the observations at that hour, averaged over 100 simulations.}
    \label{fig:qqplots_prod_day}
\end{figure}

\medskip
If we compute the 1-Wasserstein distance between the wind production reconstructed from the observations and that obtained from the simulations, averaged over 100 simulations and computed hour by hour (as in Figures~\ref{fig:qqplots_t} and~\ref{fig:qqplots_ff}), the conclusions are similar to those for the wind speed distributions: the OU-CIR model provides the best fit to the three-hourly data, except at hours 9, 12 and 15, where the OU model provides the best fit. Both affine models provide a better fit than the KNN method. We can also consider the distribution of the daily power production, that accounts for dependence between the hours of the day, see Figure~\ref{fig:qqplots_prod_day}. Once again, the OU-CIR model provides the best fit of the data, followed by the OU model. 


\begin{figure}[H]
    \centering
    \includegraphics[width=\linewidth]{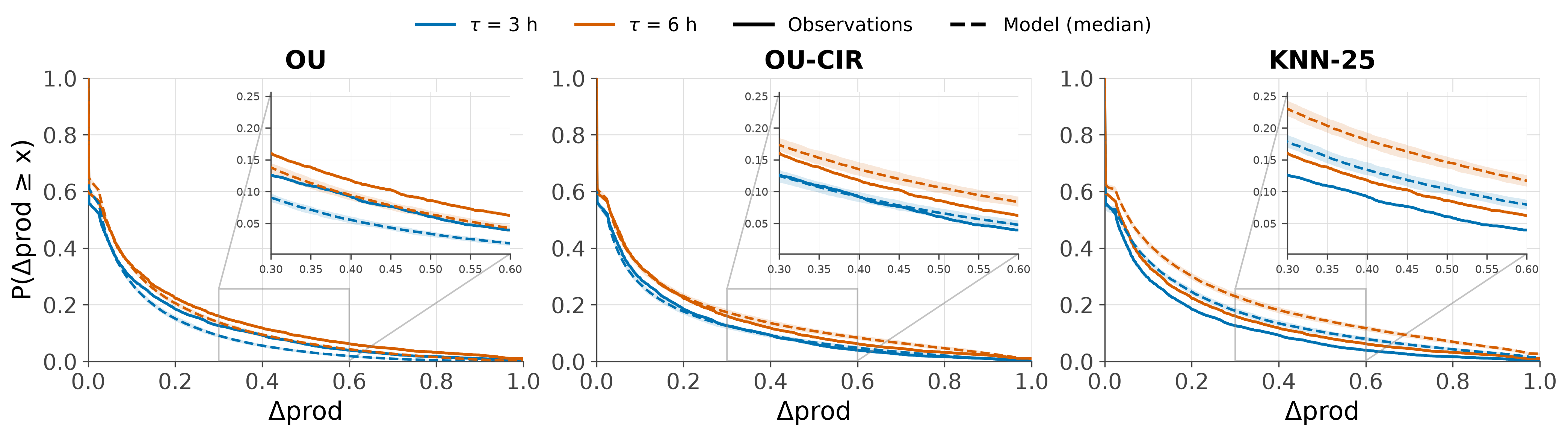}
    \caption{Empirical survival function of absolute changes in the wind production $|p_{t+\tau}-p_t|$ for $\tau =3,6$ hours for the observations and the different downscaling methods. The dashed lines for the models correspond to the median of the empirical survival function over 100 simulations, and the shaded areas represent the envelope between the 2.5\% and 97.5\% quantiles.}
    \label{fig:ramps}
\end{figure}

Another indicator considered in~\cite{benseddik2026} is the distribution of ramps, defined as the absolute changes in wind power production over different time scales, that is, the distribution of $|p_{t+\tau}-p_t|$ for different values of $\tau$, here $\tau=3$ hours and $\tau=6$ hours. This indicator measures the short-term variability of wind power production and is important for electricity grid management. The ramp distributions are shown in Figure~\ref{fig:ramps} for each downscaling method. In particular, we are interested in the frequency of ramp events exceeding 30\% of the installed capacity, see~\cite{ahn2022}. The OU-CIR model best represents the  empirical distribution of ramp events, for both $\tau=3$ hours and $\tau=6$ hours.

\begin{figure}[H]
    \centering
    \includegraphics[width=\linewidth]{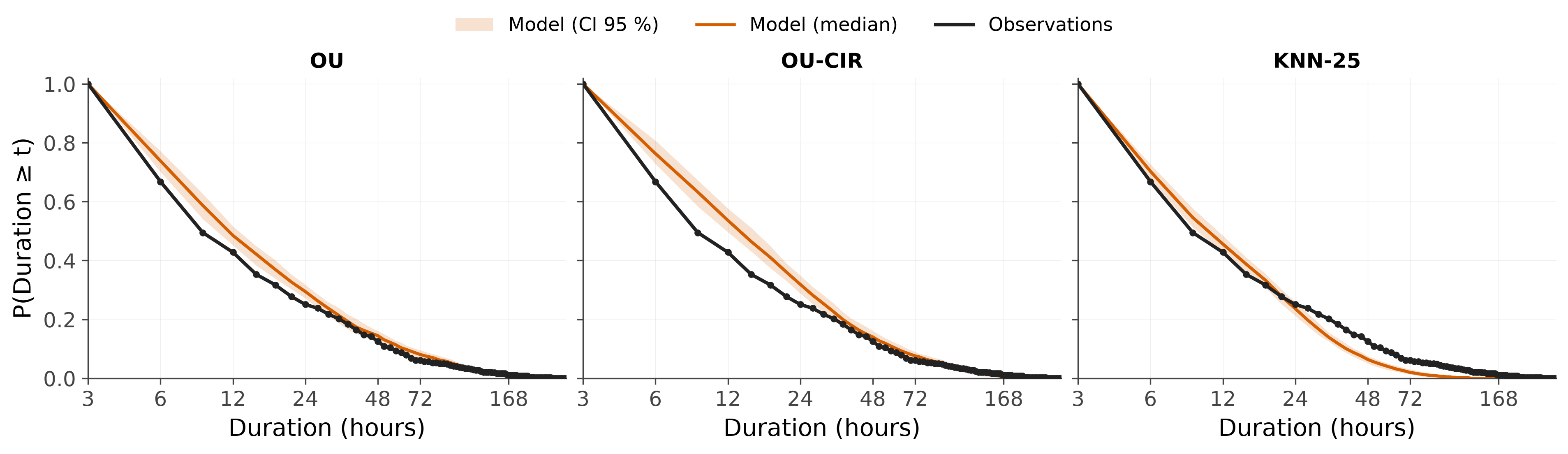}
    \caption{Empirical survival function of wind drought durations for the observations and the different downscaling methods.The solid lines for the models correspond to the median of the empirical survival function over 100 simulations, and the shaded areas represent the envelope between the 2.5\% and 97.5\% quantiles.}
    \label{fig:drought}
\end{figure}

Finally, another interesting quantity studied in~\cite{benseddik2026} is the distribution of the duration of wind droughts, that is, of periods with very low wind power production. A wind drought is defined here as a period during which the wind power production remains below a threshold $u$, taken equal to $10\%$ of the installed capacity. The duration of a wind drought is then the length of a maximal run of consecutive time steps during which the production stays below $u$, that is, the time elapsed between the first time step at which the production falls below the threshold and the last one before it rises above it again. The distribution of wind drought durations is shown in Figure~\ref{fig:drought}. The OU and OU-CIR models overestimate the survival function of drought duration for durations between 3 hours and 3 days, but represent it accurately for durations beyond 3 days. Conversely, the KNN method represents the survival function well for durations between 3 hours and 1 day, but underestimates it for durations beyond 1 day. It is therefore difficult to draw a conclusion from this indicator alone.

\section*{Acknowledgements}

The authors would like to thank the organizers of CEMRACS 2026 for providing a working environment conducive to this research work. Thomas Deschatre and Pierre Gruet acknowledge support from the FiME Lab.

\section*{Declaration of AI Usage}

We used LLMs to assist us with the final writing of the paper. The core scientific ideas, technical contents, and scientific claims are ours and our responsibility. Some computations were AI-assisted and systematically reviewed, carefully verified, to ensure strict academic and scientific accuracy.

\bibliographystyle{apalike}
\bibliography{biblio}

@article{zabel2023,
  title={The Teddy tool v1. 1: temporal disaggregation of daily climate model data for climate impact analysis},
  author={Zabel, Florian and Poschlod, Benjamin},
  journal={Geoscientific Model Development},
  volume={16},
  number={18},
  pages={5383--5399},
  year={2023},
  publisher={Copernicus Publications G{\"o}ttingen, Germany}
}

@misc{chatziandreou2026pricingsemistatichedginggreen,
      title={Pricing and Semi-static Hedging of Green Pay-as-produced Power Purchase Agreements}, 
      author={Konstantinos Chatziandreou and Sven Karbach},
      year={2026},
      eprint={2607.27814},
      archivePrefix={arXiv},
      primaryClass={q-fin.MF},
      url={https://arxiv.org/abs/2607.27814}, 
}

@article{forster2016,
  title={An open-source MEteoroLOgical observation time series DISaggregation Tool (MELODIST v0. 1.1)},
  author={F{\"o}rster, Kristian and Hanzer, Florian and Winter, Benjamin and Marke, Thomas and Strasser, Ulrich},
  journal={Geoscientific Model Development},
  volume={9},
  number={7},
  pages={2315--2333},
  year={2016},
  publisher={Copernicus Publications G{\"o}ttingen, Germany}
}

@article{allard2015,
  title={Disaggregating daily precipitations into hourly values with a transformed censored latent Gaussian process},
  author={Allard, Denis and Bourotte, Marc},
  journal={Stochastic environmental research and risk assessment},
  volume={29},
  number={2},
  pages={453--462},
  year={2015},
  publisher={Springer}
}

@article{robin2019,
  title={Multivariate stochastic bias corrections with optimal transport},
  author={Robin, Yoann and Vrac, Mathieu and Naveau, Philippe and Yiou, Pascal},
  journal={Hydrology and Earth System Sciences},
  volume={23},
  number={2},
  pages={773--786},
  year={2019},
  publisher={Copernicus Publications G{\"o}ttingen, Germany}
}

@article{michelangeli2009,
  title={Probabilistic downscaling approaches: Application to wind cumulative distribution functions},
  author={Michelangeli, P-A and Vrac, Matthieu and Loukos, Harilaos},
  journal={Geophysical Research Letters},
  volume={36},
  number={11},
  year={2009},
  publisher={Wiley Online Library}
}

@article{guo2020,
  title={Impacts of using state-of-the-art multivariate bias correction methods on hydrological modeling over North America},
  author={Guo, Qiang and Chen, Jie and Zhang, Xunchang John and Xu, Chong-Yu and Chen, Hua},
  journal={Water Resources Research},
  volume={56},
  number={5},
  pages={e2019WR026659},
  year={2020},
  publisher={Wiley Online Library}
}

@article{savalkar2024,
  title={Errors in temporal disaggregation of temperature can lead to non-negligible biases in agroecosystem risk assessment},
  author={Savalkar, Supriya and Khan, Md Redwan Ahmad and Singh, Bhupinderjeet and Pruett, Matt and Peters, R Troy and St{\"o}ckle, Claudio O and Hill, Sean E and Rajagopalan, Kirti},
  journal={Agricultural and Forest Meteorology},
  volume={349},
  pages={109952},
  year={2024},
  publisher={Elsevier}
}

@article{filahi2025,
  title={Selecting {CMIP6} models to assess the impact of climate change on energy need for heating and cooling in {E}urope},
  author={Filahi, Hajar and Omrani, Hiba and Drobinski, Philippe and Claudel, Sandra and Oueslati, Boutheina},
  journal={Theoretical and Applied Climatology},
  volume={156},
  number={2},
  pages={126},
  year={2025},
  publisher={Springer}
}

@article{eltazarov2023,
  title={Improving risk reduction potential of weather index insurance by spatially downscaling gridded climate data-a machine learning approach},
  author={Eltazarov, Sarvarbek and Bobojonov, Ihtiyor and Kuhn, Lena and Glauben, Thomas},
  journal={Big Earth Data},
  volume={7},
  number={4},
  pages={937--960},
  year={2023},
  publisher={Taylor \& Francis}
}

@article{gorner2021,
  title={Multivariate non-parametric Euclidean distance model for hourly disaggregation of daily climate data: C. G{\"o}rner et al.},
  author={G{\"o}rner, Christina and Franke, Johannes and Kronenberg, Rico and Hellmuth, Olaf and Bernhofer, Christian},
  journal={Theoretical and applied climatology},
  volume={143},
  number={1},
  pages={241--265},
  year={2021},
  publisher={Springer}
}

@article{mezghani2009,
  title={A combined downscaling-disaggregation weather generator for stochastic generation of multisite hourly weather variables over complex terrain: Development and multi-scale validation for the Upper Rhone River basin},
  author={Mezghani, Abdelkader and Hingray, B},
  journal={Journal of Hydrology},
  volume={377},
  number={3-4},
  pages={245--260},
  year={2009},
  publisher={Elsevier}
}

@article{sharif2013,
  title={Generation of daily and hourly weather variables for use in climate change vulnerability assessment},
  author={Sharif, Mohammed and Burn, Donald H and Hofbauer, Karen M},
  journal={Water resources management},
  volume={27},
  number={5},
  pages={1533--1550},
  year={2013},
  publisher={Springer}
}

@article{muller2018,
  title={Temporal rainfall disaggregation using a multiplicative cascade model for spatial application in urban hydrology},
  author={M{\"u}ller, Hannes and Haberlandt, Uwe},
  journal={Journal of Hydrology},
  volume={556},
  pages={847--864},
  year={2018},
  publisher={Elsevier}
}

@article{molnar2005,
  title={Preservation of rainfall properties in stochastic disaggregation by a simple random cascade model},
  author={Molnar, Peter and Burlando, Paolo},
  journal={Atmospheric Research},
  volume={77},
  number={1-4},
  pages={137--151},
  year={2005},
  publisher={Elsevier}
}

@article{walter1967,
  title={Notes on the utilization of records from third order climatological stations for agricultural purposes},
  author={Walter, A},
  journal={Agricultural Meteorology},
  volume={4},
  number={2},
  pages={137--143},
  year={1967},
  publisher={Elsevier}
}

@article{johnson1977b,
  title={The Monthly Mean Diurnal Temperature Curve},
  author={Johnson, ME and Fitzpatrick, EA},
  journal={Archiv f{\"u}r Meteorologie, Geophysik und Bioklimatologie, Serie B},
  volume={25},
  pages={265--274},
  year={1977},
  publisher={Springer}
}

@article{parton1981,
  title={A model for diurnal variation in soil and air temperature},
  author={Parton, William J and Logan, Jesse A},
  journal={Agricultural meteorology},
  volume={23},
  pages={205--216},
  year={1981},
  publisher={Elsevier}
}

@article{kossieris2018,
  title={A rainfall disaggregation scheme for sub-hourly time scales: Coupling a {B}artlett-{L}ewis based model with adjusting procedures},
  author={Kossieris, Panagiotis and Makropoulos, Christos and Onof, Christian and Koutsoyiannis, Demetris},
  journal={Journal of hydrology},
  volume={556},
  pages={980--992},
  year={2018},
  publisher={Elsevier}
}

@article{koutsoyiannis2001,
  title={Rainfall disaggregation using adjusting procedures on a Poisson cluster model},
  author={Koutsoyiannis, Demetris and Onof, Christian},
  journal={Journal of Hydrology},
  volume={246},
  number={1-4},
  pages={109--122},
  year={2001},
  publisher={Elsevier}
}

@article{aguiar1992,
  title={TAG: A time-dependent, autoregressive, Gaussian model for generating synthetic hourly radiation},
  author={Aguiar, Ricardo and Collares-Pereira, MTAG},
  journal={Solar energy},
  volume={49},
  number={3},
  pages={167--174},
  year={1992},
  publisher={Elsevier}
}

@article{schillinger2026,
  title={EnScale: Temporally-consistent multivariate generative downscaling via proper scoring rules},
  author={Schillinger, Maybritt and Samarin, Maxim and Shen, Xinwei and Knutti, Reto and Meinshausen, Nicolai},
  journal={Journal of Advances in Modeling Earth Systems},
  volume={18},
  number={8},
  pages={e2025MS005593},
  year={2026},
  publisher={Wiley Online Library}
}

@article{schmidt2025,
  title={A generative framework for probabilistic, spatiotemporally coherent downscaling of climate simulation},
  author={Schmidt, Jonathan and Schmidt, Luca and Strnad, Felix M and Ludwig, Nicole and Hennig, Philipp},
  journal={npj Climate and Atmospheric Science},
  volume={8},
  number={1},
  pages={270},
  year={2025},
  publisher={Nature Publishing Group UK, London}
}

@article{sottinen2014,
  title={Generalized {G}aussian bridges},
  author={Sottinen, Tommi and Yazigi, Adil},
  journal={Stochastic Processes and their Applications},
  volume={124},
  number={9},
  pages={3084--3105},
  year={2014},
  publisher={Elsevier}
}

@incollection{filipovic2009,
  author    = {Filipovi{\'c}, Damir and Mayerhofer, Eberhard},
  title     = {Affine Diffusion Processes: Theory and Applications},
  booktitle = {Advanced Financial Modelling},
  editor    = {Albrecher, Hansj{\"o}rg and Runggaldier, Wolfgang J. and Schachermayer, Walter},
  series    = {Radon Series on Computational and Applied Mathematics},
  volume    = {8},
  publisher = {Walter de Gruyter},
  address   = {Berlin},
  year      = {2009},
  pages     = {125--164},
}

@article{duffie2003,
author = {Duffie, Darrell and Filipovi{\'c}, Damir and Schachermayer, Walter},
title = {Affine Processes and Applications in Finance},
journal = {The Annals of Applied Probability},
year = {2003},
volume = {13},
number = {3},
pages = {984--1053},
doi = {10.1214/aoap/1060202833},
url = {https://doi.org/10.1214/aoap/1060202833},
publisher = {Institute of Mathematical Statistics}
}

@book{alfonsi2015,
  author    = {Alfonsi, Aur{\'e}lien},
  title     = {Affine Diffusions and Related Processes: Simulation, Theory and Applications},
  series    = {Bocconi \& Springer Series},
  volume    = {6},
  publisher = {Springer},
  address   = {Cham},
  year      = {2015},
  doi       = {10.1007/978-3-319-05221-2},
}

@article{botev2017,
  title={The normal law under linear restrictions: simulation and estimation via minimax tilting},
  author={Botev, Zdravko I},
  journal={Journal of the Royal Statistical Society Series B: Statistical Methodology},
  volume={79},
  number={1},
  pages={125--148},
  year={2017},
  publisher={Oxford University Press}
}

@article{arenas2020,
  title={Stochastic modelling of wind speeds based on turbulence intensity},
  author={Arenas-L{\'o}pez, J Pablo and Badaoui, Mohamed},
  journal={Renewable Energy},
  volume={155},
  pages={10--22},
  year={2020},
  publisher={Elsevier}
}

@article{bensoussan2016,
  title={{C}ox-{I}ngersoll-{R}oss model for wind speed modeling and forecasting},
  author={Bensoussan, Alain and Brouste, Alexandre},
  journal={Wind Energy},
  volume={19},
  number={7},
  pages={1355--1365},
  year={2016},
  publisher={Wiley Online Library}
}

@article{benth2019,
  title={On non-negative modeling with {CARMA} processes},
  author={Benth, Fred Espen and Rohde, Victor},
  journal={Journal of Mathematical Analysis and Applications},
  volume={476},
  number={1},
  pages={196--214},
  year={2019},
  publisher={Elsevier}
}

@article{mostafa2025,
  title={Periodic mean-reverting stochastic differential equations and parameter estimations for seasonal data},
  author={Mostafa, Fahad and JS Allen, Linda},
  journal={Stochastic Models},
  volume={41},
  number={4},
  pages={413--444},
  year={2025},
  publisher={Taylor \& Francis}
}

@article{benth2005,
  title={Stochastic modelling of temperature variations with a view towards weather derivatives},
  author={Benth, Fred Espen and {\v{S}}altyt{\.e}-Benth, Jūrat{\.e}},
  journal={Applied mathematical finance},
  volume={12},
  number={1},
  pages={53--85},
  year={2005},
  publisher={Taylor \& Francis}
}

@article{benth2011,
  title={Weather derivatives and stochastic modelling of temperature},
  author={Benth, Fred Espen and {\v{S}}altyt{\.e} Benth, J{\=u}rat{\.e}},
  journal={International Journal of Stochastic Analysis},
  volume={2011},
  number={1},
  pages={576791},
  year={2011},
  publisher={Wiley Online Library}
}

@article{richardson1981,
  title={Stochastic simulation of daily precipitation, temperature, and solar radiation},
  author={Richardson, Clarence W},
  journal={Water resources research},
  volume={17},
  number={1},
  pages={182--190},
  year={1981},
  publisher={Wiley Online Library}
}

@article{wilks1999,
  title={The weather generation game: a review of stochastic weather models},
  author={Wilks, Daniel S and Wilby, Robert L},
  journal={Progress in physical geography},
  volume={23},
  number={3},
  pages={329--357},
  year={1999},
  publisher={Sage Publications, Sage CA: Thousand Oaks, CA}
}

@article{keller2011,
  title={Affine processes are regular},
  author={Keller-Ressel, Martin and Schachermayer, Walter and Teichmann, Josef},
  journal={Probability Theory and Related Fields},
  volume={151},
  number={3},
  pages={591--611},
  year={2011},
  publisher={Springer}
}

@article{cuchiero2016,
  title={Affine processes on symmetric cones},
  author={Cuchiero, Christa and Keller-Ressel, Martin and Mayerhofer, Eberhard and Teichmann, Josef},
  journal={Journal of theoretical probability},
  volume={29},
  number={2},
  pages={359--422},
  year={2016},
  publisher={Springer}
}

@article{doob1957,
  title={Conditional Brownian motion and the boundary limits of harmonic functions},
  author={Doob, Joseph L},
  journal={Bulletin de la Soci{\'e}t{\'e} math{\'e}matique de France},
  volume={85},
  pages={431--458},
  year={1957}
}

@article{hu2025,
  title={Statistical disaggregation-A Monte Carlo approach for imputation under constraints},
  author={Hu, Shenggang and Dai, Hongsheng and Meng, Fanlin and Aslett, Louis and Pollock, Murray and Roberts, Gareth O},
  journal={Scandinavian Journal of Statistics},
  volume={52},
  number={3},
  pages={1376--1421},
  year={2025},
  publisher={Wiley Online Library}
}

@article{broadie2006,
  title={Exact simulation of stochastic volatility and other affine jump diffusion processes},
  author={Broadie, Mark and Kaya, {\"O}zg{\"u}r},
  journal={Operations research},
  volume={54},
  number={2},
  pages={217--231},
  year={2006},
  publisher={INFORMS}
}

@article{benseddik2026,
  title={Hourly disaggregation of daily wind projections: an analogue-based, spatially coherent approach to support energy applications},
  author={Benseddik, Zainab and Bloomfield, Hannah and Roug{\'e}, Charles},
  journal={Environmental Research: Energy},
  volume={3},
  number={2},
  pages={025028},
  year={2026},
  publisher={IOP Publishing}
}

@incollection{scott2005,
  author    = {Scott, David W. and Sain, Stephan R.},
  title     = {Multidimensional Density Estimation},
  booktitle = {Data Mining and Data Visualization},
  editor    = {Rao, C. R. and Wegman, E. J. and Solka, J. L.},
  series    = {Handbook of Statistics},
  volume    = {24},
  publisher = {Elsevier},
  year      = {2005},
  pages     = {229--261},
  doi       = {10.1016/S0169-7161(04)24009-3},
}

@article{carrillo2013,
  title={Review of power curve modelling for wind turbines},
  author={Carrillo, C and Monta{\~n}o, AF Obando and Cidr{\'a}s, J and D{\'\i}az-Dorado, Eloy},
  journal={Renewable and Sustainable Energy Reviews},
  volume={21},
  pages={572--581},
  year={2013},
  publisher={Elsevier}
}

@article{macleod2018,
  title={Transforming climate model output to forecasts of wind power production: how much resolution is enough?},
  author={MacLeod, Dave and Torralba, Ver{\'o}nica and Davis, Melanie and Doblas-Reyes, Francisco},
  journal={Meteorological Applications},
  volume={25},
  number={1},
  pages={1--10},
  year={2018},
  publisher={Wiley Online Library}
}

@article{ahn2022,
  title={A practical metric to evaluate the ramp events of wind generating resources to enhance the security of smart energy systems},
  author={Ahn, EunJi and Hur, Jin},
  journal={Energies},
  volume={15},
  number={7},
  pages={2676},
  year={2022},
  publisher={MDPI}
}

@article{alfonsi2024,
  title={A stochastic volatility model for the valuation of temperature derivatives},
  author={Alfonsi, Aur{\'e}lien and Vadillo, Nerea},
  journal={IMA Journal of Management Mathematics},
  volume={35},
  number={4},
  pages={737--785},
  year={2024},
  publisher={Oxford University Press}
}

@book{robert1999,
  title={Monte Carlo statistical methods},
  author={Robert, Christian P and Casella, George},
  volume={2},
  year={1999},
  publisher={Springer}
}

\newpage

\appendix
\section{Proofs}
\label{app:proofs}
\subsection{Proof of Proposition~\ref{prop:markov}}
\label{app:proof_of_prop_markov}

Let us start by proving the recursion formula for $q^{(i)}_{n}$. For $y \in \mathbf{R}^d$, and $n=1,\ldots,l-1$, and any bounded measurable function $g:\mathbf{R}^p \to \mathbf{R}$, we have
\[
\begin{split}
\mathbf{E}\big[g(S^{(i)}_n) \mid X^{(i)}_{n-1}=y \big] &= \mathbf{E}\big[ \mathbf{E}\big[ g(S^{(i)}_{n+1} + W_n X^{(i)}_{n})\mid X^{(i)}_{n} \big] \mid X^{(i)}_{n-1}=y \big]\\
&=\int_{\mathbf{R}^d} \mathbf{E}\big[ g(S^{(i)}_{n+1} + W_n x)\mid  X^{(i)}_{n}=x \big] p^{(i)}_{n}(x|y)dx \\
&= \int_{\mathbf{R}^d} \int_{\mathbf{R}^p} g(s+W_n x) q^{(i)}_{n+1}(s\mid x) p^{(i)}_{n}(x|y)dsdx\\
&= \int_{\mathbf{R}^p}  g(s)\int_{\mathbf{R}^d}q^{(i)}_{n+1}(s-W_nx\mid x) p^{(i)}_{n}(x|y)dxds.
\end{split}
\]
Therefore, we have
\[
q^{(i)}_{n}(s|y)  = \int_{\mathbf{R}^d}q^{(i)}_{n+1}(s-W_nx\mid x) p^{(i)}_{n}(x|y)dx,
\]
\[
p_{X^{(i)}_{n}, S^{(i)}_{n} \mid X^{(i)}_{n-1}}(x,s \mid y) = p_{S^{(i)}_{n} \mid X^{(i)}_{n}}(s \mid x) p^{(i)}_{n}(x|y) = q^{(i)}_{n+1}(s-W_nx \mid x) p^{(i)}_{n}(x|y),
\]
and
\[
p_{X_{n}^{(i)} \mid S^{(i)}_n, X^{(i)}_{n-1}}(x \mid s,y) = \frac{ q^{(i)}_{n+1}(s-W_nx \mid x) p^{(i)}_{n}(x|y)}{q^{(i)}_n(s \mid y)}.
\]

\subsection{Proof of Proposition~\ref{prop:fourier}}
\label{app:proof_of_prop_fourier}
We use the convention $S^{(i)}_{l+1} = 0$, so that $S_n^{(i)} = W_nX^{(i)}_n + S_{n+1}^{(i)}$ for $n=1,\ldots,l$, and
$\widehat q_{l+1}(u\mid x)=1=\exp(A^{(i)}_{l+1}(u)+B^{(i)}_{l+1}(u)^\top x)$ with $A_{l+1}=B_{l+1}=0$. For $n=1,\dots,l$, we have
\[
\begin{split}
\widehat q_n(u\mid y)&=\mathbf{E}[e^{ u^\top S_n^{(i)}}\mid X^{(i)}_{n-1}=y] \\
&= \mathbf{E}\big[e^{ u^\top W_nX_n^{(i)}}\mathbf{E}[e^{ u^\top S_{n+1}^{(i)}} \mid X^{(i)}_n]\mid X^{(i)}_{n-1}=y\big]\\
&= \mathbf{E}\big[e^{ u^\top W_nX_n^{(i)}}\widehat q_{n+1}^{(i)}(u|X_n^{(i)})\mid X^{(i)}_{n-1}=y\big]
\end{split}
\]
Let us assume that  
\[\widehat q^{(i)}_{n+1}(u\mid x)=\exp\big(A^{(i)}_{n+1}(u)+B^{(i)}_{n+1}(u)^\top x\big)\quad\text{for all }x\in\mathbf R^d.
\]
Since $\Psi(t,T,u) \in \mathcal{U}$, see~\cite[Definition 2.1]{filipovic2009}, $B^{(i)}_{n+1}(u) + W_n^{\top}u\in \mathbf{U}$ and we get
\[
\begin{split}
\widehat q_n(&u\mid y) =e^{A^{(i)}_{n+1}(u)}\,\mathbf E\Big[e^{ \big(W_n^{\top}u + B^{(i)}_{n+1}(u)\big)^{\top}X_n^{(i)}}\Big|\;X^{(i)}_{n-1}=y\Big]\\
&=\exp\big(A^{(i)}_{n+1}(u)+\phi(t_{n-1}^{(i)}, t_n^{(i)}, W_n^{\top}u + B^{(i)}_{n+1}(u)) + \psi(t_{n-1}^{(i)}, t_n^{(i)}, W_n^{\top}u + B^{(i)}_{n+1}(u))^{\top}y \big).
\end{split}
\]
We conclude by backward induction.

\subsection{Proof of Proposition~\ref{prop:cir_exact_multi}}
\label{app:proof_cir_exact_multi}

We first establish the joint distribution of the auxiliary
variables and the CIR observations. We then show that the
rejection step produces the correct conditional distribution
of the auxiliary arrays $(N,M)$, and we conclude using the
Gamma-Dirichlet decomposition.

For each factor $j$, the Poisson--Gamma representation
of the CIR transition law gives
\[
N_{0,j}\sim
\mathrm{Poisson}(c_j\rho_j x_{0,j}),
\]
and, for $n=1,\ldots,l$,
\[
X_{j,t_n}\mid N_{n-1,j}
\sim
\mathrm{Gamma}(\alpha_j+N_{n-1,j},c_j),
\]
\[
N_{n,j}\mid X_{j,t_n}
\sim
\mathrm{Poisson}(c_j\rho_j X_{j,t_n}).
\]
Here $N_{l,j}$ is an auxiliary variable whose
introduction does not change the marginal distribution
of the observations.

Integrating out $X_{j,t_n}$, we obtain
\[
\begin{aligned}
&\mathbf{P}(N_{n,j}=k\mid N_{n-1,j})\\
&=
\int_0^\infty
\frac{e^{-c_j\rho_j x}(c_j\rho_j x)^k}{k!}
\frac{c_j^{\alpha_j+N_{n-1,j}}}
{\Gamma(\alpha_j+N_{n-1,j})}
x^{\alpha_j+N_{n-1,j}-1}e^{-c_jx}\,dx\\
&=
\frac{\Gamma(\alpha_j+N_{n-1,j}+k)}
{\Gamma(\alpha_j+N_{n-1,j})k!}
p_j^{\alpha_j+N_{n-1,j}}(1-p_j)^k,
\end{aligned}
\]
where $p_j=(1+\rho_j)^{-1}$. Thus
\[
N_{n,j}\mid N_{n-1,j}
\sim
\mathrm{NB}(\alpha_j+N_{n-1,j},p_j),
\]
as stated in the first step of the algorithm.

Moreover, by Bayes' formula, the conditional density of $X_{j,t_n}$ given $(N_{n-1,j},N_{n,j})$ is proportional to
\[
x^{
\alpha_j+N_{n-1,j}+N_{n,j}-1}
e^{-c_j(1+\rho_j)x}.
\]
Consequently, conditionally on the entire array $N$,
the observations are independent, with
\[
X_{j,t_n}\mid N
\sim
\mathrm{Gamma}(a_{n,j},r_j),
\]
where
\[
a_{n,j}=\alpha_j+N_{n-1,j}+N_{n,j},
\qquad
r_j=c_j(1+\rho_j).
\]

Set $V_{n,j}=w_nX_{j,t_n}$. Since $w_n>0$,
\[
V_{n,j}\mid N
\sim
\mathrm{Gamma}
\left(a_{n,j},\frac{r_j}{w_n}\right).
\]
We now use a common-rate Gamma mixture representation.
For $a>0$ and $0<\lambda\le R$, if
\[
M\sim\mathrm{NB}\left(a,\frac{\lambda}{R}\right),
\qquad
V\mid M\sim\mathrm{Gamma}(a+M,R),
\]
then $V\sim\mathrm{Gamma}(a,\lambda)$.
Indeed, its marginal density is
\[
\begin{aligned}
f_V(v)
&=
\sum_{m=0}^{\infty}
\frac{\Gamma(a+m)}{\Gamma(a)m!}
\left(\frac{\lambda}{R}\right)^a
\left(1-\frac{\lambda}{R}\right)^m
\frac{R^{a+m}}{\Gamma(a+m)}
v^{a+m-1}e^{-Rv}\\
&=
\frac{\lambda^a}{\Gamma(a)}
v^{a-1}e^{-Rv}
\sum_{m=0}^{\infty}
\frac{((R-\lambda)v)^m}{m!}\\
&=
\frac{\lambda^a}{\Gamma(a)}
v^{a-1}e^{-\lambda v}.
\end{aligned}
\]
Applying this identity with
$\lambda=r_j/w_n$ gives the representation
\[
M_{n,j}\mid N
\sim
\mathrm{NB}
\left(a_{n,j},\frac{r_j}{Rw_n}\right)
\]
and
\[
V_{n,j}\mid(N,M)
\sim
\mathrm{Gamma}(a_{n,j}+M_{n,j},R),
\]
independently over $n$ and $j$.

Recall that
\[
S=\sum_{n=1}^{l}\sum_{j=1}^{d}V_{n,j}.
\]
As the Gamma variables have the same rate $R$,
their sum satisfies
\[
S\mid(N,M)\sim
\mathrm{Gamma}(A_0+K,R),
\]
where
\[
A_0=l\sum_{j=1}^{d}\alpha_j
\]
and
\[
K=\sum_{n=1}^{l}\sum_{j=1}^{d}
(N_{n-1,j}+N_{n,j}+M_{n,j}).
\]
It follows that
\[
f_{S\mid N,M}(s)
=
\frac{R^{A_0+K}}{\Gamma(A_0+K)}
s^{A_0+K-1}e^{-Rs},
\qquad s>0.
\]
Denote by $\pi(N,M)$ the joint probability mass
function of the auxiliary arrays generated in the
first two steps of the algorithm. By Bayes' formula, $\mathbf{P}(N,M\mid S=s)$ is proportional to $\pi(N,M)f_{S\mid N,M}(s)$ and then to
\[\pi(N,M)\frac{(Rs)^K}{\Gamma(A_0+K)}.
\]

To obtain this conditional distribution by rejection
sampling, consider

\[
b(k)=\frac{(Rs)^k}{\Gamma(A_0+k)},
\qquad k\in\mathbf{N} .
\]
For every $k\ge0$,
\[
\frac{b(k+1)}{b(k)}
=
\frac{Rs}{A_0+k}.
\]
Therefore, $b$ is nondecreasing up to its maximum
and nonincreasing thereafter. In particular,
\[
k_\star=\max\{0,\lceil Rs-A_0\rceil\}
\]
is a maximiser of $b$ on $\mathbf{N} $.
Consequently
\[
0<
\frac{b(K)}{b(k_\star)}
\le1,
\]
and
\[
\frac{b(K)}{b(k_\star)}
=
(Rs)^{K-k_\star}
\frac{\Gamma(A_0+k_\star)}
{\Gamma(A_0+K)}.
\]
This is precisely the acceptance probability
in~\eqref{eq:cir_acceptance}. Since the proposal distribution is $\pi(N,M)$,
the accepted arrays have probability mass function
proportional to
\[
\pi(N,M)\frac{(Rs)^K}{\Gamma(A_0+K)}.
\]
They therefore follow exactly the conditional
distribution of $(N,M)$ given $S=s$.

There remains to sample the observations conditionally
on these accepted arrays and on the constraint.
Given $(N,M)$, the random variables $V_{n,j}$
are independent Gamma variables with common rate
$R$ and shape parameters $a_{n,j}+M_{n,j}$.
The Gamma--Dirichlet decomposition implies that
\[
\left(\frac{V_{n,j}}{S}\right)_{
\substack{1\le n\le l,\;1\le j\le d}}
\]
is independent of $S$ and follows a Dirichlet
distribution with parameters
$(a_{n,j}+M_{n,j})_{n,j}$.

Hence, if
\[
G_{n,j}\sim
\mathrm{Gamma}(a_{n,j}+M_{n,j},1)
\]
are independent, then
\[
(V_{n,j})_{n,j}\mid(N,M,S=s)
\overset{(d)}{=}
\left(
s\frac{G_{n,j}}
{\displaystyle\sum_{k=1}^{l}
\sum_{i=1}^{d}G_{k,i}}
\right)_{n,j},
\]
where $\overset{(d)}{=}$ features equality of probability distributions. Since $X_{j,t_n}=V_{n,j}/w_n$, we obtain
\[
(X_{j,t_n})_{n,j}\mid(N,M,S=s)
\overset{(d)}{=}
\left(
\frac{s}{w_n}
\frac{G_{n,j}}
{\displaystyle\sum_{k=1}^{l}
\sum_{i=1}^{d}G_{k,i}}
\right)_{n,j},
\]
which coincides with~\eqref{eq:cir_exact_output}.

Combining the conditional distribution of the
accepted auxiliary arrays with the preceding
Gamma-Dirichlet representation yields that the law of $(Z_{t_n})_{n=1,\ldots,l}$ is the same as the law of $(X_{t_n})_{n=1,\ldots,l}$ given $S=s$ where $Z_0=x_0$. Finally, by construction,
\[
\sum_{n=1}^{l}w_n
\sum_{j=1}^{d}Z_{j,t_n}
=
s\frac{
\displaystyle\sum_{n=1}^{l}
\sum_{j=1}^{d}G_{n,j}}
{\displaystyle\sum_{k=1}^{l}
\sum_{i=1}^{d}G_{k,i}} = s,
\]
which completes the proof.

\end{document}